%% file: pilotpower_main.tex
\documentclass[11pt]{article}
\usepackage[margin=1in]{geometry}
\usepackage[authordate-trad,noibid,backend=biber,natbib]{biblatex-chicago}

\usepackage{amsmath}
\usepackage{amsthm}
\usepackage{amssymb}
\usepackage[nopatch]{microtype}
\usepackage{graphicx}
\usepackage{placeins}
\usepackage{booktabs}
\usepackage[T1]{fontenc}
\usepackage[english]{babel}
\usepackage{csquotes}
\usepackage{setspace}
\usepackage[normalem]{ulem} %
\usepackage[hidelinks]{hyperref}
\newtheorem{proposition}{Proposition}

\newtheorem{assumption}{Assumption}
\newcommand{\E}{\mathbb{E}}
\newcommand{\V}{\mathbb{V}}

\newcommand{\cN}{\mathcal{N}}
\newcommand{\taustd}{\tau_\textrm{std}}
\newcommand{\taustdhat}{\hat\tau_\textrm{std}}

\renewcommand{\l}{\left}
\renewcommand{\r}{\right}

\title{How Much Should You Trust Your Power Analysis? The Pitfalls of Ignoring Sampling Uncertainty}

\author{Shiyao Liu\thanks{China Center for Economic Research, ISSCAD, NSD, Peking University. Email: \texttt{shiyaoliu@nsd.pku.edu.cn}. Joint first authors in alphabetical order.} \and Teppei Yamamoto\thanks{Faculty of Political Science and Economics, Waseda University.}}
\date{}

\begin{document}
\maketitle

\begin{abstract}
 Political scientists routinely use power analysis when designing empirical studies. While textbooks explain power analysis as a calculation given hypothetical values of unknown parameters, researchers commonly use empirical information to set those values, such as results from a pilot study or a previous experiment. We show that this practice is problematic due to neglected uncertainty in the empirically obtained parameter values. We investigate the statistical properties of empirically informed power calculations both analytically and via simulations. Our results show that both power and the minimum required sample size obtained through such procedures tend to perform poorly under scenarios resembling typical political science applications. We offer practical guidelines for empirical researchers on when to (and not to) trust power analysis results.
\end{abstract}

\section{Introduction}
\label{sec:introduction}
 With the surge of randomized experiments, pre-analysis plans, and pre-registration, power analysis has become a routine practice in political science. Evidence in Governance and Politics (EGAP), for example, recommends it as an ``important component of a pre-analysis plan'' and asks whether a researcher has conducted one in registrations \citep{egap_pap}. Some grant agencies \mbox{\citep[][]{NSF}} and academic journals \citep{JEXPS} also consider power calculations as a key factor during their review process.

Power analysis uses statistical power, the probability of rejecting a false null hypothesis, to evaluate study designs under practical constraints. Two versions exist: researchers calculate the power attainable with a fixed sample size or, conversely, the minimum required sample size (MRSS) to attain a target power (e.g., 80\%). 

In both cases, researchers must input values for unknown parameters, i.e., the effect size. Statistics textbooks typically present these values as hypothetical and fixed, but researchers often draw on empirical information, such as pilot experiments or prior studies, to choose them. 

To examine how researchers choose these inputs in practice, we survey all political science pre-registrations in the Open Science Foundation registry in 2024 with some discussion of sample-size rationales\footnote{Of the 1,393 entries with unique identifiers under the ``sample size rationale'' label, we excluded 742 empty or qualitative entries and 71 that referred to attachments. We hand-coded the remaining 580.}. Table~\ref{tab:osf-2024} summarizes the results. We find that 84 (14.5\%, the second largest category) explicitly use either pilot or prior-study evidence to select an effect-size input. The most frequent rationale is resource constraints (166, 28.6\%), although some of them also mention a lack of prior studies. In sum, using empirical information from pilot or previous studies for power calculation appears quite prevalent.

\begin{table}[]
\centering
\resizebox{0.5\textwidth}{!}{%
\begin{tabular}{@{}lll@{}}
\toprule
Type                              & Count                   & Proportion \\ \midrule
Cost/resource constraints         & 166                     & 28.6\%     \\
Empirical information  & 84                      & 14.5\%     \\
Sample size of previous study & 35                      & 6.0\%      \\
Part of a larger study              & 31                      & 5.3\%      \\
Universe                          & 18                      & 3.1\%      \\ \midrule
Input source not mentioned           & 246                     & 42.4\%     \\ \midrule
Total                             & 580                     & 100.0\%    \\ \bottomrule
\end{tabular}%
}
\caption{Review of Sample Size Rationale Entry in Metadata of OSF in 2024}
\label{tab:osf-2024}
\end{table}

In this note, we characterize how sampling uncertainty in an input propagates through the power function and the MRSS equation, and show that it can render both plug-in calculations largely uninformative in empirically relevant political science settings.

First, we show analytically that plug-in power can be biased even when the pilot effect estimate is unbiased, and that plug-in MRSS may have no finite mean. Second, existing corrections we tested do not generally eliminate this bias or even determine its direction. Third, our simulations show that both outputs can be too dispersed in empirically relevant settings to be useful. We therefore recommend choosing effect-size inputs on substantive grounds and displaying sensitivity across plausible values. When reporting a power calculation with a pilot or prior study-informed estimate, researchers should also propagate its uncertainty and report it.

Existing literature has already cautioned against using noisy pilot effect estimates in power calculations and analyzed important sources of bias \citep{KraMinNodTin2006,AlbLak2018,DeclareDesign2019}. We extend this line of research through a formal analysis of the expectation of plug-in power, establishing conditions under which plug-in MRSS has no finite mean, and showing that consistency can coexist with this infinite-moment behavior at every finite pilot size.

More broadly, our study joins recent research advancing the understanding and use of power analysis in political science. This literature examines how baseline outcomes and repeated measures can improve design efficiency \citep{BroockmanKallaSekhon2017,CliffordSheagleyPiston2021,JordanOllerenshawTrexler2026}, diagnoses inadequate power in existing research and particular estimator classes \citep{ArelBundockEtAl2026,Weiss2024}, and incorporates cost-effectiveness objectives into sample-size planning \citep{WangEtAl2026}. Whereas these studies examine design choices, empirical benchmarks, or planning objectives, we focus on characterizing the repeated-sampling behavior of pilot-informed plug-in calculations.

\section{Pilot-informed Power Calculations}
\label{sec:framework}

Consider a fully randomized experiment estimating the average treatment effect $\tau$ of a binary treatment $Z$ on an outcome $Y$. Of $N_f$ randomly sampled subjects, $n_{f1}$ are assigned to the treatment and $n_{f0}=N_f-n_{f1}$ to the control condition. An independent pilot\footnote{The same plug-in logic applies when the effect input comes from a previous study rather than a dedicated pilot. A previous-study estimate is also subject to sampling uncertainty, but the power calculation treats the input as fixed. Our results apply to either source under the stated sampling conditions. Using an estimate from a previous study also requires assumptions about the comparability of the population, treatment, outcome, and analysis across studies. Differences in these may create additional uncertainty that we do not model here.} uses the same treatment and outcome on $N_p$ subjects from the same population, with $n_{p1}$ treated and $n_{p0}=N_p-n_{p1}$ in control. We treat this finite population as a random sample from a superpopulation, with $\tau$ denoting the superpopulation average treatment effect. Both experiments sample subjects without replacement from the finite population. Expectations and variances account for both stages of sampling \citep{ONe2014}.

To illustrate our argument, we use the textbook two-sample test with an asymptotic normal reference distribution, and reserve the discussion of more sophisticated power analysis tools \citep[e.g.,][]{green2016simr,BlaCooCopHum2019} for future research. For a normal approximation to hold, the planned full experiment, not necessarily the pilot, must be large enough for the Central Limit Theorem to apply\footnote{The conditions for a normal approximation to the treatment effect estimator are not especially restrictive. Appendix~\ref{app:alternative-tests} illustrates the analysis with discrete outcomes and a covariate-adjusted estimator, as well as a one-sided test.}. For a two-sided test of $H_0:\tau=0$ at level $\alpha$, power in the full experiment is
\begin{equation}
\psi=
1-\Phi\left(
z_{1-\alpha/2}
-\frac{\tau}{
\sqrt{\frac{S_0^2}{n_{f0}}+\frac{S_1^2}{n_{f1}}}}
\right)
+\Phi\left(
-z_{1-\alpha/2}
-\frac{\tau}{
\sqrt{\frac{S_0^2}{n_{f0}}+\frac{S_1^2}{n_{f1}}}}
\right),
\label{eq:power_gen}
\end{equation}
where $\Phi$ is the standard normal CDF, $z_q=\Phi^{-1}(q)$, $\tau$ is the true ATE, and $S_z^2=\V(Y\mid Z=z)$. As $Y$ is the measured outcome, this variance $S_z^2$ may reflect both variation in the underlying outcome and measurement error, which we do not differentiate for our purposes\footnote{We assume that measurement is sufficiently comparable across the pilot and planned full experiment for the pilot to inform the relevant measured-outcome variance. Differences in measurement procedures or error properties may introduce additional uncertainty that we do not model here.}. For a covariate-adjusted regression, the outcome $Y$ can be replaced with the residualized outcome, and results follow similarly (see Appendix~\ref{app:covariate-adjustment}).

We further assume that the treatment and control group sizes are equal, which is the allocation most frequently adopted in practice. We also assume constant outcome variance \footnote{Appendix~\ref{app:Decomposition-of-the} shows that uncertainty in the effect estimate, rather than the variance estimate, drives most of the bias. Allowing group variances to differ therefore produces similar patterns.} across groups.
\begin{assumption}\label{as:equal-assignment}
(equal treatment allocation) $n_{d1}=n_{d0}=N_d/2$, $d\in\{f,p\}$.
\end{assumption}
\begin{assumption}\label{as:const-out-var}
(constant outcome variance) $S_1^2=S_0^2\equiv\sigma^2$.
\end{assumption}

Under these assumptions\footnote{Except where stated otherwise, we impose no parametric form on the outcome distribution. Following \citet[p.~282]{ONe2014}, finite population values are iid conditional on the superpopulation distribution. Subjects are sampled without replacement from the realized finite population, so sampling draws are dependent conditional on that finite population. Appendix~\ref{app:powerestbias} explains this distinction.}, power depends on the test size $\alpha$, the planned sample size $N_f$, and the standardized effect $\taustd=\tau/\sigma$:

\begin{equation}
g(\taustd;N_f,\alpha)=
1-\Phi\left(z_{1-\alpha/2}-\frac{\taustd\sqrt{N_f}}{2}\right)
+\Phi\left(-z_{1-\alpha/2}-\frac{\taustd\sqrt{N_f}}{2}\right).
\label{eq:power}
\end{equation}
Here, $\alpha$ and $N_f$ are design choices, whereas $\taustd$ is a population quantity, which itself is the target for the full experiment, and is thus unknown during the research design stage.

Now we consider the practice where researchers plug in $\taustdhat$, a difference-in-means estimator for $\taustd$, obtained from a pilot or previous study on $N_p$ subjects,
\begin{equation}
\hat{\tau}\ =\ \frac{\sum YZ}{n_{p1}}-\frac{\sum Y(1-Z)}{n_{p0}},\quad
\hat{\sigma}\ =\ \sqrt{\frac{s_{p1}^2+s_{p0}^2}{2}}.
\label{eq:tausigest}
\end{equation}
Here, $s_{p1}^2=\big[\sum Y^2Z-(\sum YZ)^2/n_{p1}\big]/(n_{p1}-1)$ and $s_{p0}^2=\big[\sum Y^2(1-Z)-(\sum Y(1-Z))^2/n_{p0}\big]/(n_{p0}-1)$ are the sample outcome variances within the treatment and control groups, respectively, so that $\hat{\sigma}$ estimates the common within-arm outcome standard deviation. The standardized effect estimate is $\taustdhat=\hat{\tau}/\hat{\sigma}$, and the reported plug-in power is
\begin{equation}
\widehat{\psi}=g(\taustdhat;N_f,\alpha).
\label{eq:power_est}
\end{equation}

We consider $\widehat\psi$ to be analogous to an estimator, so we can characterize the probability distribution of this quantity and quantify its statistical uncertainty. Appendix~\ref{app:bayes-sensitivity} discusses how this distribution relates to a Bayesian perspective in which researchers assign prior probabilities to plausible effect sizes, as well as its interpretation from the frequentist, repeated-sampling perspective.

For a target power $\psi$, neglecting the smaller tail\footnote{Retaining both tails gives the unrounded MRSS to be $4d_{\alpha,\psi}^{\,2}/\taustd^2$ (Equation~\eqref{app:eq:mrss-full}), where the numerator is a function of $\alpha$ and $\psi$, and does not depend on $\taustd$.} in Equation~\eqref{eq:power}, the required sample size is

\begin{equation}
h(\taustd;\psi,\alpha)
=
\frac{4\left(z_{1-\alpha/2}-z_{1-\psi}\right)^2}{\taustd^2}.
\label{eq:mrss}
\end{equation}
The integer MRSS rounds this quantity upward. A pilot-informed calculation therefore reports
\begin{equation}
\widehat{MRSS}
=
\left\lceil h(\taustdhat;\psi,\alpha)\right\rceil.
\label{eq:mrss_est}
\end{equation}

Both plug-in quantities in equations~\eqref{eq:power_est} and \eqref{eq:mrss_est} are nonlinear functions of $\taustdhat=\hat{\tau}/\hat{\sigma}$. Under equal allocation, standard sampling theory gives
\begin{equation}
\E[\hat{\tau}]=\tau,\quad
\V[\hat{\tau}]=\frac{4\sigma^2}{N_p},\quad
\frac{\hat{\tau}-\tau}{2\sigma/\sqrt{N_p}}
\stackrel{d}{\longrightarrow}\cN(0,1),
\label{eq:std_sampling}
\end{equation}
and
\begin{equation*}
\E[\hat{\sigma}^2]=\sigma^2,\quad
\V[\hat{\sigma}^2]
=\frac{1}{N_p}\left(\kappa-\frac{N_p-6}{N_p-2}\sigma^4\right),\quad
\frac{\hat{\sigma}^2}{\sigma^2}
\stackrel{\mathrm{approx.}}{\sim}\frac{\chi^2(\nu)}{\nu},
\end{equation*}
where $\kappa=(\kappa_1+\kappa_0)/2$, $\kappa_z=\E[(Y(z)-\E[Y(z)])^4]<\infty$, and $\nu=2\sigma^4/\V[\hat{\sigma}^2]$. Appendix~\ref{app:baseline} derives these results by applying the sample-variance moment formulas in \citet{ONe2014} separately to the two pilot arms. Thus, $\hat{\psi}$ is consistent as $N_p\to\infty$, as is the unrounded MRSS calculation when $\taustd\neq0$.

However, because both plug-in calculations are nonlinear functions of the estimated inputs, even unbiased input estimates may yield biased power or MRSS calculations. Since pilot study sample sizes ($N_p$) are typically small, the bias can be substantial and drive the problems we discuss below.

\subsection{Power Calculation}

We first examine the plug-in power calculation in Equation~\eqref{eq:power_est}, which uses the pilot estimate in Equation~\eqref{eq:tausigest} to calculate power for a contemplated full-study sample size\footnote{Appendix~\ref{app:absolute-pilot-effect} shows that using the absolute value of the pilot effect estimate leaves the two-sided power and MRSS calculations unchanged.}. For example, \citet{tausanovitch_2015} used a prior pilot to report that a proposed study of 2,000 respondents had 88\% power to detect an effect half\footnote{Using half the pilot estimate can be considered a practical approach to coping with uncertainty in the pilot estimate; below, we directly analyze the consequences of that uncertainty by propagating it to the power and MRSS calculation results.} as large as the pilot estimate.

Under Assumptions~\ref{as:equal-assignment} and~\ref{as:const-out-var}, substituting $\taustdhat$ into Equation~\eqref{eq:power_gen} and setting $\alpha=0.05$ gives
\begin{equation}
\hat{\psi}=
1-\Phi\left(1.96-\frac{\taustdhat\sqrt{N_f}}{2}\right)
+\Phi\left(-1.96-\frac{\taustdhat\sqrt{N_f}}{2}\right).
\label{eq:power_est_approx}
\end{equation}
Because the normal CDF is neither globally convex nor globally concave, Jensen's inequality does not determine the direction of the bias. Even an unbiased $\taustdhat$ can therefore produce either upward or downward bias in $\hat{\psi}$. Moreover, neither consistency nor asymptotic normality as $N_p\to\infty$ guarantees accurate estimates when pilot samples are small.

\begin{proposition}
\label{prop:power}
Under Assumptions~\ref{as:equal-assignment} and~\ref{as:const-out-var}, $\hat{\psi}$ is generally biased\footnote{See Appendix~\ref{app:bayes-sensitivity} for an interpretation.} for $\psi$.
\end{proposition}
\begin{proof}
See Appendix~\ref{app:prop1proof}.
\end{proof}
In Appendix~\ref{app:powerestbias}, we explore further approximations by assuming that potential outcomes are normally distributed within each treatment arm. Our analysis yields two additional predictions using a quadratic approximation to the normal CDF. Holding other parameters fixed, bias approaches zero as $\taustd$ increases because both estimated and true power approach one. Increasing $N_f$, however, may increase or decrease bias depending on the remaining parameters, due to the indeterminate convexity of the normal CDF.

Can the bias be corrected with an existing technique? In Appendix~\ref{app:biascorrection}, we examine several common methods, but find that none of them mitigate the bias. Bootstrap and jackknife corrections perform poorly for this nonlinear bias \citep{cordeiro2014introduction}. The method of \citet{mackinnon1998approximate} requires an analytical bias function, which is unavailable in our case. A modified version that uses a simulated bias function also fails to improve performance.

Together, these results show that plug-in power can be biased, that the correction methods examined in Appendix~\ref{app:biascorrection} do not reliably remove this bias, and that its magnitude and direction vary across designs. We therefore turn to Monte Carlo simulations to demonstrate these patterns across the range of political science applications in Section~\ref{sec:magnitude}.

\subsection{Minimum Required Sample Size}

We next examine MRSS, another power calculation that is often empirically informed. For example, \citet{yarrow_evan_2013} used a 100-participant pilot to obtain an MRSS range of 342 to 1,043 for 90\% power and selected $N=1{,}000$ for the full study\footnote{Their calculation used ANOVA for a factorial design, so our two-sample results do not apply directly.}.

Unlike the power function, which involves the normal CDF and is neither globally convex nor globally concave, the MRSS calculation is inversely proportional to the squared effect size. As a result, effect-size inputs close to zero can produce arbitrarily large sample-size requirements, making uncertainty in the input especially consequential.

We begin by making the following assumption on the density of $\taustdhat$.
\begin{assumption}
\label{as:f-tau-bound}
(positive density near zero) The density of $\taustdhat$ remains bounded away from zero as $\taustdhat$ approaches zero from at least one side.
\end{assumption}
Assumption~\ref{as:f-tau-bound} allows a wide range of distributions for $\taustdhat$: it requires neither an infinite nor a positive density at exactly zero, and it does not require support on both sides of zero. For example, the assumption holds for a half-normal distribution, whose support lies on only one side of zero. Conversely, the assumption would fail when an estimation or selection rule excludes every value in a neighborhood of zero. For example, if $|\taustdhat|\geq\delta>0$, $\widehat{MRSS}$ is bounded above by $\lceil 4(z_{1-\alpha/2}-z_{1-\psi})^2/\delta^2 \rceil$ and therefore has a finite mean. See Appendix~\ref{app:mrss} for technical details.

Under this assumption, we can show that the expectation of the pilot-informed MRSS diverges.
\begin{proposition}
\label{prop:mrss}
Under Assumptions~\ref{as:equal-assignment}, \ref{as:const-out-var}, and~\ref{as:f-tau-bound}, $\E[\widehat{MRSS}]=\infty$.
\end{proposition}
\begin{proof}
See Appendix~\ref{app:consist-N}.
\end{proof}
Proposition~\ref{prop:mrss} also implies that the variance of $\widehat{MRSS}$ is undefined. In the simulations presented below (Figure~\ref{fig:mrss-grid}), rare pilot estimates of $\taustdhat$ close to zero, whether positive or negative, can produce extremely large MRSS estimates that dominate the simulated mean. 

Despite this instability, an infinite mean at every finite pilot size is consistent with the large-sample result. As $N_p\to\infty$, $\taustdhat$ can converge to a nonzero $\taustd$ even though the mean of $\widehat{MRSS}$ remains infinite for every finite $N_p$. Further, our result does not require a particular parametric family for the outcome distribution. It holds whenever the distribution of $\taustdhat$ satisfies Assumption~\ref{as:f-tau-bound}.

\section{Monte Carlo evidence}
\label{sec:magnitude}

We now illustrate the analytical results with Monte Carlo exercises. Each design is repeated 1,000 times. Appendices \ref{app:power-grids} and \ref{app:mrss} record the technical details and robustness checks of these simulations.

\subsection{Power calculation}
For each pilot, we draw equally sized treatment and control groups from $\mathcal{N}(\tau,4^2)$ and $\mathcal{N}(0,4^2)$, respectively. We estimate the treatment effect and both group variances, then insert them into the power calculation. We vary $\taustd$ from zero to one, the pilot size over $N_p\in\{50,250,450,650\}$, and the planned full-study size over $N_f\in\{100,500,900,1300\}$.

\begin{figure}[!h]
\centering
\includegraphics[width=0.82\textwidth]{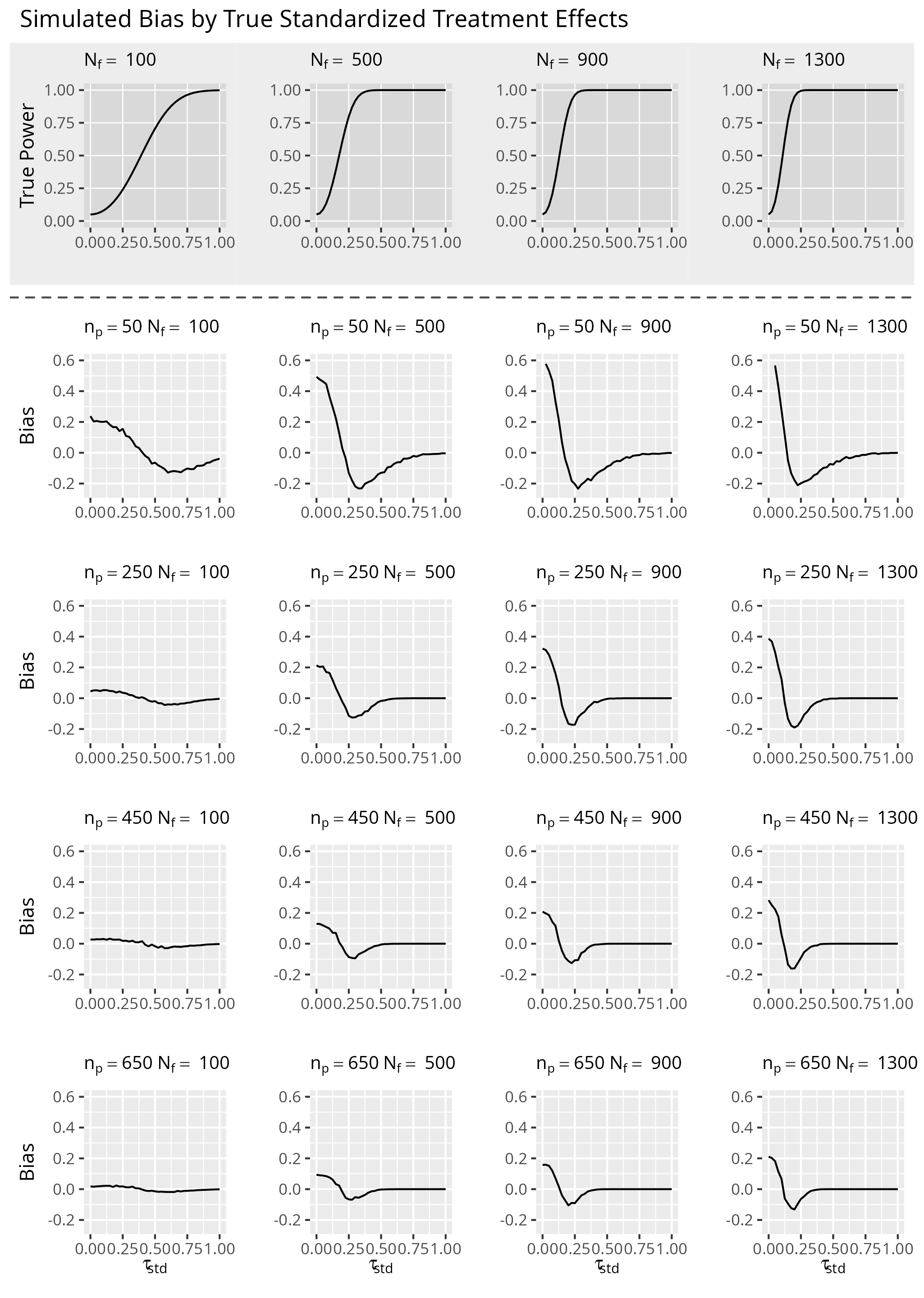}
\caption{Monte Carlo bias of the plug-in power calculation. The top row shows power at the true standardized effect. Subsequent rows show bias, with pilot size varying by row and full-study size by column.}
\label{fig:power-bias}
\end{figure}

\begin{figure}[!h]
\centering
\includegraphics[width=0.82\textwidth]{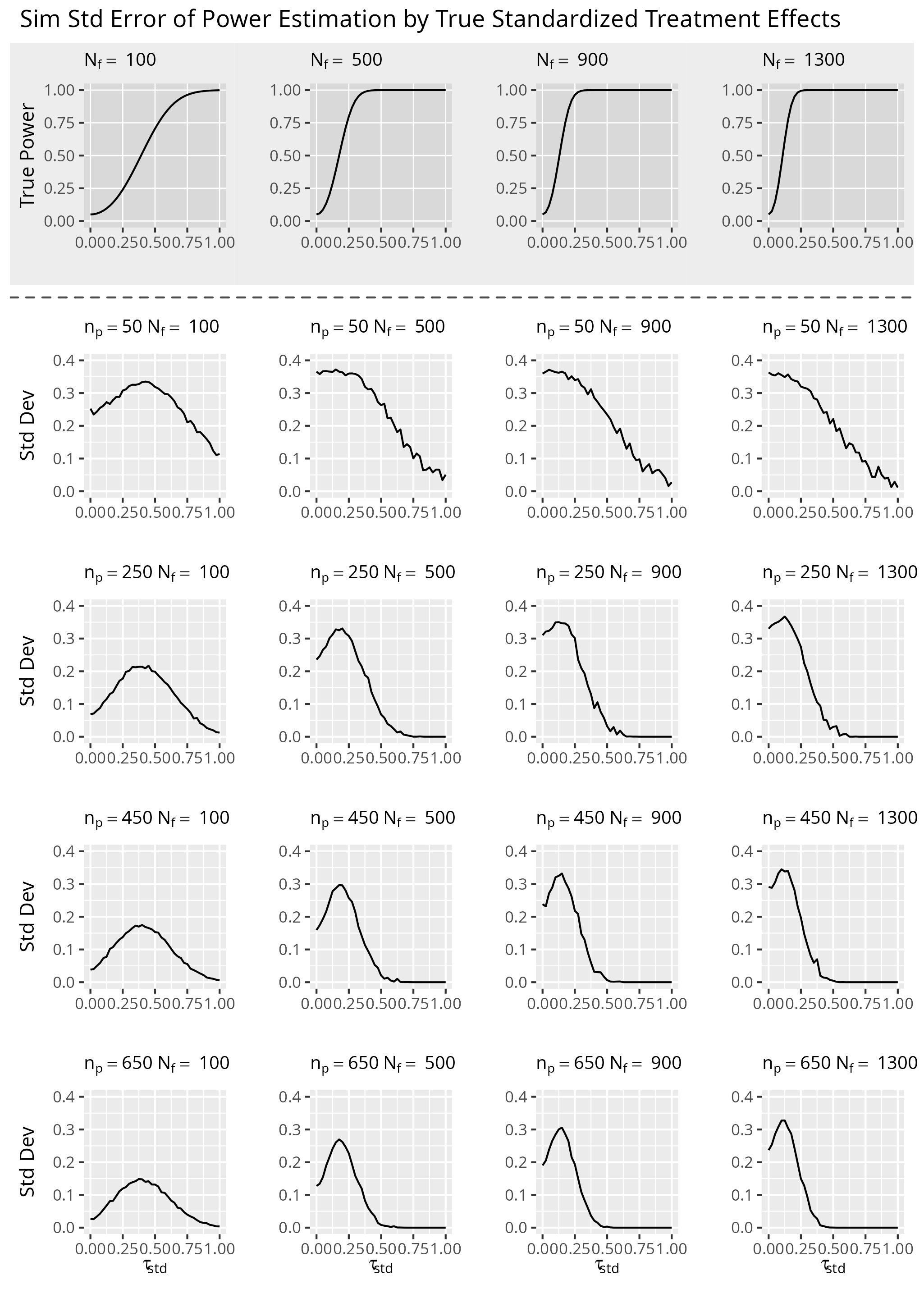}
\caption{Monte Carlo standard deviation of the plug-in power calculation. The top row shows power at the true standardized effect. Subsequent rows show the standard deviation across the 1,000 pilot draws.}
\label{fig:power-sd}
\end{figure}

Across these simulated designs, Figures~\ref{fig:power-bias} and \ref{fig:power-sd} reveal five patterns, all consistent with the theory in Section~\ref{sec:framework} and Appendix~\ref{app:powerproof}. First, bias is substantial across a wide range of parameter values and has no uniform direction. In the second row and third column of Figure~\ref{fig:power-bias}, for example, bias is positive and largest near zero, crosses zero around $\taustd=0.175$, and then fades as power approaches one. Its absolute value exceeds 0.1 across a wide range of scenarios. Second, the calculation is often imprecise. When $N_p=50$ and $N_f=100$, its Monte Carlo standard deviation (Figure~\ref{fig:power-sd}) exceeds 0.1 throughout $\taustd\in[0,1]$. In most other panels, it falls below 0.1 only once $\taustd$ exceeds approximately 0.4, except when the pilot is much larger than the planned study. Third, holding $\taustd$ fixed, bias generally grows with $N_f/N_p$. Fourth, the effect threshold above which bias becomes negligible varies from about 0.3 to 0.8 across designs. As a rule of thumb for typical full-experiment sizes of $N_f\ge500$, bias is generally small once $\taustd>0.5$, because power is already close to one in our simulated range of $N_f$. Fifth, holding $N_f$ fixed, absolute bias generally decreases as $N_p$ increases. This pattern is consistent with the asymptotic result: because plug-in power is bounded, consistency implies that its bias and variance vanish as the pilot grows.

Finally, the first row of Figure~\ref{fig:power-bias} shows that the power function is convex in some regions and concave in others. With a noisy pilot input, researchers generally cannot know which curvature region contains the true effect. This ambiguity, together with the limitations discussed in Appendix~\ref{app:biascorrection}, hinders usual bias correction procedures.

In the Online Appendix, we report two additional sets of simulations, which examine whether these patterns depend on the choices made in our baseline design with normally distributed outcomes. Appendix~\ref{app:Decomposition-of-the} decomposes the source of bias. When we hold the outcome variance at its true value and estimate only the effect, the bias follows the same pattern as above. When we hold the effect at its true value and estimate only the variance, the bias nearly disappears. This holds under both the normal baseline and a heavier-tailed outcome distribution. The bias is therefore driven by imprecision in the effect estimate rather than the variance estimate. Appendix~\ref{app:alternative-tests} repeats the exercise for a one-sided test, a discrete (Bernoulli) outcome, and a covariate-adjusted estimator. All three produce similar patterns of bias and dispersion.

\subsection{Minimum required sample size}
\label{sec:mrss-simulation}

For MRSS, we set $\alpha=0.05$ and target power $\psi=0.80$. We vary $\taustd\in\{0.125,0.25,0.5,1\}$ and $N_p$ from 10 to 5,000. Each pilot again draws equally sized groups from $\mathcal{N}(\tau,4^2)$ and $\mathcal{N}(0,4^2)$. To illustrate that uncertainty in the effect estimate alone can produce instability in MRSS, we assume that researchers know the true outcome standard deviation, $\sigma=4$, and use it to standardize $\hat\tau$ before applying Equation~\eqref{eq:mrss_est}.

\begin{figure}[!h]
\centering
\includegraphics[width=0.72\textwidth]{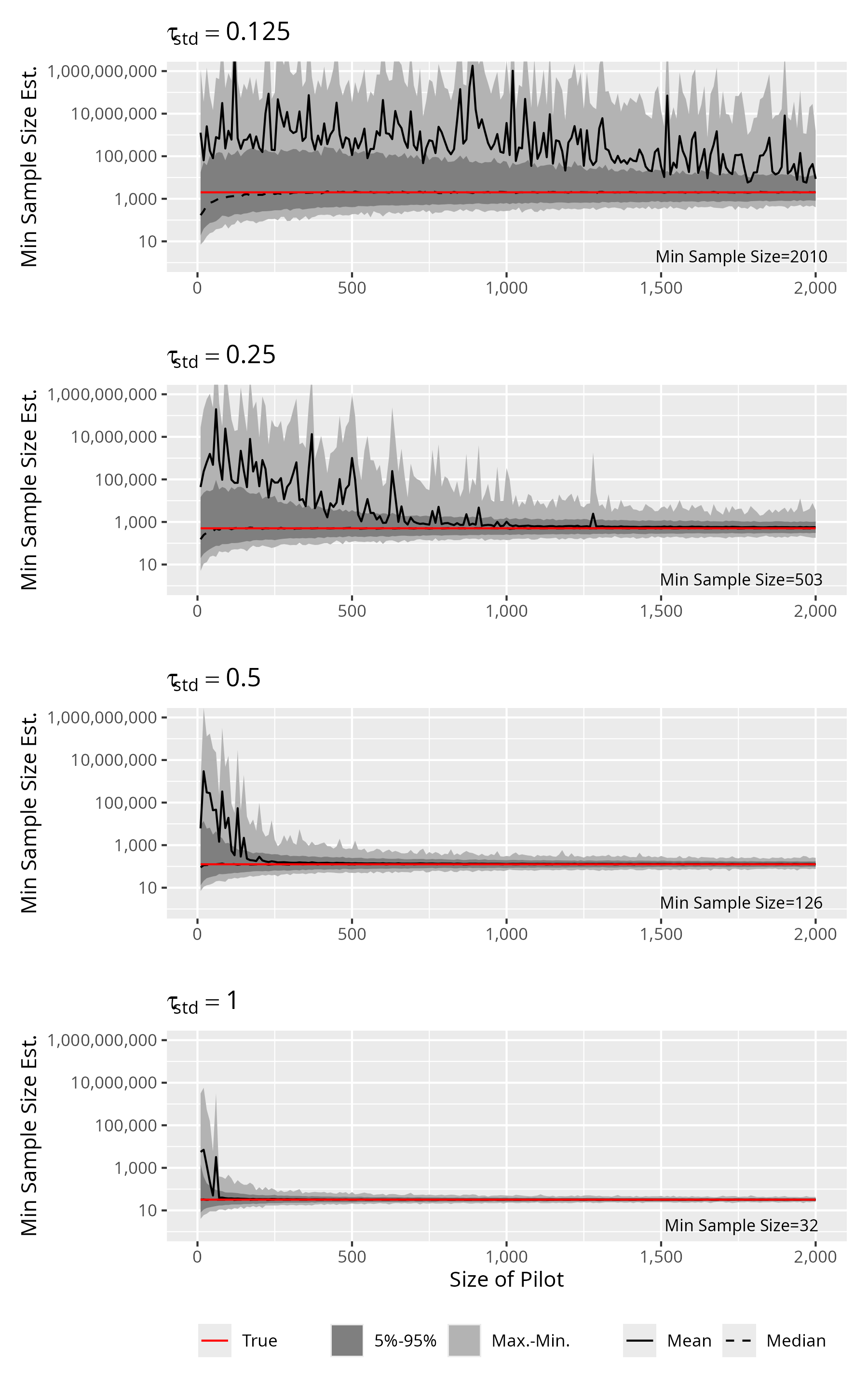}
\caption{Sampling distributions of plug-in MRSS across pilot sizes and four true standardized effects. On the logarithmic vertical axis, shaded bands show the simulated range and central 90\% interval; lines show the sample mean, median, and MRSS at the true input.}
\label{fig:mrss-grid}
\end{figure}

Figure~\ref{fig:mrss-grid}, plotted on a log scale, shows striking variability and heavily right-skewed MRSS distributions across the parameter grid. For pilot sizes smaller than the corresponding true MRSS, the simulated mean exceeds the 95th percentile in more than 90\% of cases. Consider $\taustd=0.25$, a value representing a common scenario in political science (see Section~\ref{subsec:polisci}). Its true MRSS is 503 when $\psi=0.8$ and $\alpha=0.05$. With $N_p=100$, the 1,000 estimates of $\taustdhat$ range\footnote{The numbers we report only illustrate the sampling pattern under our random seeds. Another simulation run with different seeds may yield different extremes and means.} from $-0.444$ to $0.944$, with a central 90\% interval from $-0.109$ to $0.582$. The resulting MRSS estimates range from 36 to 1,181 million, with a central 90\% interval from 93 to 26,012. Their mean is 1.30 million, while their median is only 516. On the $\log_{10}$ scale, the corresponding mean and median are 2.930 and 2.713, and the central 90\% interval is 1.968--4.415.

Even with an unusually large pilot of $N_p=2{,}000$, MRSS estimates for $\taustd=0.25$ range from 181 to 3,578. Their central 90\% interval is 304 to 1,035, their mean is 567, and their median is 500. At the more favorable but atypically large effect $\taustd=1$, a pilot of $N_p=500$ produces estimates from 21 to 73, with a central 90\% interval from 24 to 43 and a mean and median of 33 and 32. Yet the true MRSS is only 32, and the pilot ATE is almost always statistically significant, making a separate full-study MRSS calculation of limited value. 

Thus, MRSS calculations based on empirical standardized-effect estimates are unhelpfully variable in empirically relevant settings. When they become stable, the pilot itself is generally already large enough to detect the effect.

\paragraph{MRSS after a Promising Pilot.}
In practice, researchers often proceed with an experiment after a ``promising'' pilot, e.g., when a pilot estimate shows an effect size estimate with a $t$-statistic in the range of 1 to 2. We examine this procedure. The procedure excludes estimates near zero, which produce the largest MRSS values in Figure~\ref{fig:mrss-grid}. The resulting MRSS calculation may also have a finite mean, because the selected distribution no longer satisfies Assumption~\ref{as:f-tau-bound}. 

This procedure is, however, fundamentally problematic because it implicitly fixes the admissible MRSS range even {\it before} the pilot. For example, with $N_p=100$, $\alpha=0.05$, and target power $\psi=0.80$, this ``promising'' criterion has already restricted $\widehat{MRSS}$ to the range of 197--785 regardless of any input from the pilot (Online Appendix Equation~\ref{app:eq:selected-mrss-range}). Further, such a criterion can also discard otherwise worthwhile studies: if $\taustd=0.25$, 40.1\% of pilots fall below the threshold and lead to abandonment. Further details can be found in Appendix~\ref{app:selection}.

\subsection{Where We Are in Political Science}
\label{subsec:polisci}

To anchor our simulations to a realistic scale, we collected 410 standardized effects from experiments published in the \emph{American Journal of Political Science}, \emph{American Political Science Review}, \emph{Journal of Politics}, and \emph{Political Analysis} between 2015 and 2024. Appendix~\ref{app:literature} details the selection and effect-recovery procedure.

\begin{figure}[!h]
\centering
\includegraphics[width=0.82\textwidth]{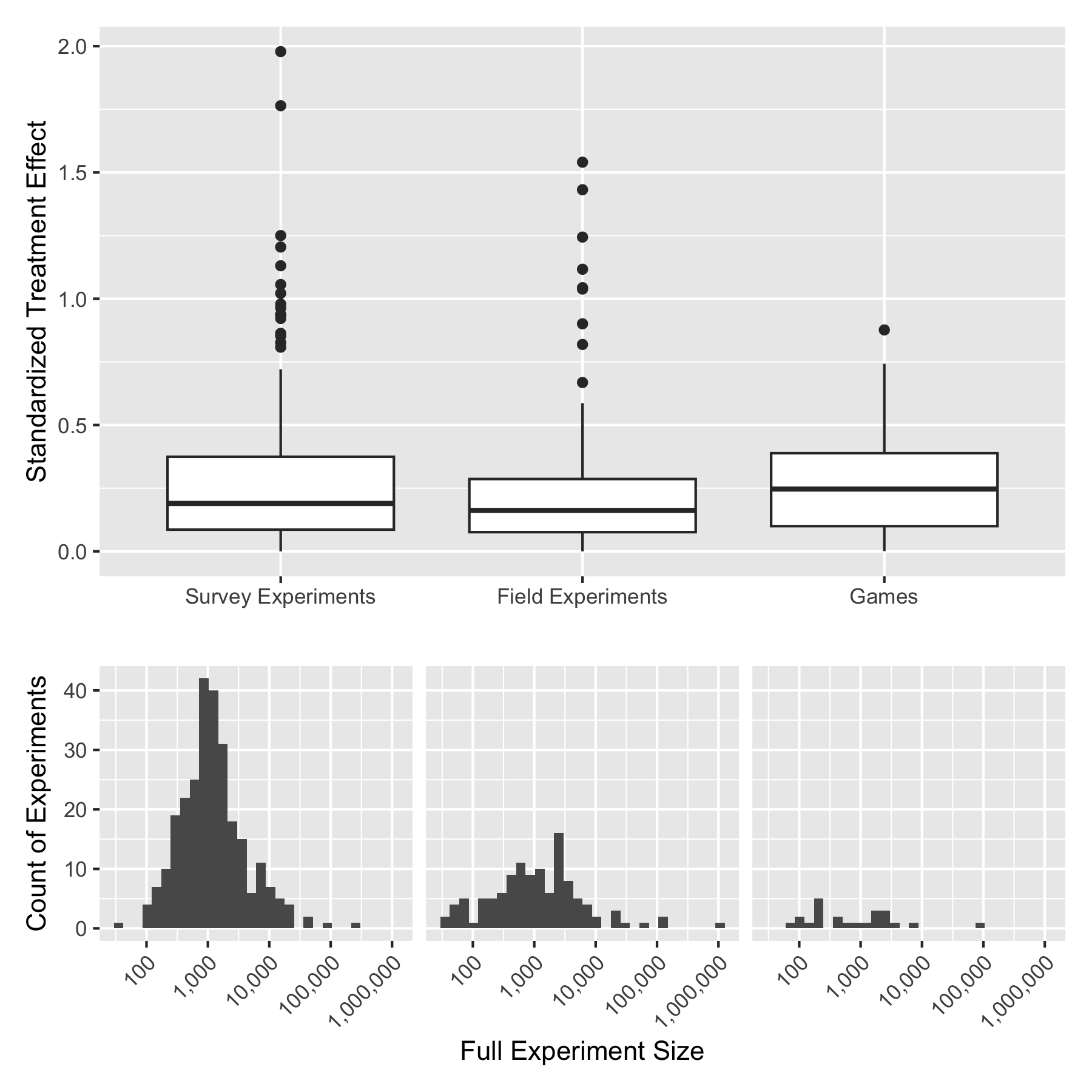}
\caption{Distribution of recovered absolute standardized effects and full-study sample sizes in four leading political science journals, 2015--2024, by study type.}
\label{fig:litrev}
\end{figure}

The median absolute standardized effect is $0.183$, the interquartile range is $0.082$ to $0.354$, and 49.5\% of observations fall between $0.10$ and $0.40$. The median full-study sample size is $N_f=1{,}060$. Survey experiments have a median near $0.19$, field experiments a slightly smaller median, and games a slightly larger one. These estimates, however, likely overrepresent large effects \citep{SchSch2019} because the collection is selected on publication, reporting, and recoverability. Even so, the reported effects cluster in the region where Figures~\ref{fig:power-bias} and \ref{fig:power-sd} show that plug-in power is most sensitive and dispersed. The value $\taustd=0.25$, used in the MRSS simulations in Section~\ref{sec:mrss-simulation}, lies near the center of this observed range.

\FloatBarrier
\section{Concluding Remarks and Practical Advice}
\label{sec:implications}

To conclude, our results caution against using a point estimate from a pilot or previous study as the sole effect-size input for power or MRSS. At the effect sizes observed in Section~\ref{sec:magnitude}, the probability distribution of plug-in power can be centered away from true power and substantially dispersed. The corresponding distribution of plug-in MRSS is highly right-skewed and may have no finite mean. Thus, researchers should not rely on these calculations alone to determine a study's adequacy or sample size. Instead, we advise researchers to consider this input uncertainty carefully and report the output distribution or an uncertainty interval along with the power or MRSS computed  at the point estimate. They may also use simulation-based tools such as DeclareDesign to propagate this uncertainty through power calculations \citep{DeclareDesign2019}.

We further recommend considering the minimum detectable effect size (MDES), for which a pilot can also provide useful information. For a fixed design, MDES gives the smallest standardized effect the design can detect with power $\psi$, without requiring an effect-size input. For example, at $\alpha=0.05$, $\psi=0.8$, and a planned $N_f=1{,}000$, the minimum detectable effect size is $0.177$ (Equation~\ref{app:eq:mdes}). When suitable auxiliary data are unavailable or not used, a pilot can supply an estimate of the measured-outcome variance \citep{LeoEtAl2011}. Consider a job-training program where a small pilot estimates the standard deviation of hourly wage to be $\$3$. On the original outcome scale, the MDES is $\$3\times 0.177\approx \$0.531$. A funder can then decide whether to support the study by judging whether this treatment effect would be substantively worth detecting. Because the pilot estimate of the outcome standard deviation is nearly unbiased (Appendix~\ref{app:baseline}), the resulting MDES on the original outcome scale is also nearly unbiased. 

Our analysis builds on longstanding cautions about observed-effect power calculations and small pilots \citep{GelCar2014,AlbLak2018}. Our contribution is to compare formally how the same uncertain input propagates through the power and MRSS calculations for a baseline design in which the full experiment is large enough for the normal approximation to the treatment-effect estimator to be valid. Extensions to alternative estimators, randomization inference, confidence bands, finite-sample power calculations via chi-squared or $F$ reference distributions, and more complex designs are promising future directions.

In short, our practical advice is to choose effects for substantive reasons, display sensitivity, and quantify uncertainty whenever empirical evidence supplies the input.

\paragraph{Acknowledgments}
We thank Tara Slough, Matthew Simonson, Clayton Webb, and seminar participants at MIT Gov/Lab, New York University Abu Dhabi, Peking University, and the University of Hong Kong for helpful comments and suggestions. We are also grateful to Wenxin Lin, Yilin Lu, and Tomoya Sasaki for research assistance. Earlier versions were presented at the 2020 Society for Political Methodology Annual Meeting, 2024 Asian PolMeth, and the 2024 American Political Science Association Annual Meeting. An earlier version circulated as \href{https://www.nsd.pku.edu.cn/docs/2026-01/04d0825558cb4ab29a63ff16c62e8e5e.pdf}{\textit{How Much Should You Trust Your Power Calculation Results? Power Analysis as an Estimation Problem}}.

\paragraph{Use of Artificial Intelligence}
OpenAI Codex (GPT-5, GPT-6.1) and Anthropic Claude (Sonnet 5) were used between August 23 and December 1, 2026, to assist with restructuring the revision, drafting and editing prose and \LaTeX, checking consistency between the code and the manuscript, correcting code, and checking calculations, citations, cross-references, and document compilation. The authors supplied the original manuscript, data, code, and all substantive decisions. They reviewed and revised all AI-assisted output, verified the mathematical claims, citations, and reported results, and take full responsibility for the final manuscript. The AI did not generate any figures appearing in the manuscript.

\paragraph{Funding Statement}
This research was supported by grants from Peking University.

\paragraph{Competing Interests}
The authors declare no competing interests.

\printbibliography

\def\pilotpowerAppendixIncluded{1}
\begin{refsection}

\input{pilotpower_app.tex}
\end{refsection}

\end{document}

%% file: pilotpower_app.tex
\clearpage
\section*{Online Appendix}
\renewcommand{\theHsection}{appendix.\arabic{section}}
\renewcommand{\theHsubsection}{appendix.\arabic{section}.\arabic{subsection}}
\renewcommand{\theHequation}{appendix.\arabic{equation}}
\renewcommand{\theHfigure}{appendix.\arabic{figure}}
\renewcommand{\theHtable}{appendix.\arabic{table}}
\setcounter{section}{0}
\setcounter{equation}{0}
\setcounter{figure}{0}
\setcounter{table}{0}

\renewcommand{\theequation}{A.\arabic{equation}}
 \renewcommand{\thefigure}{A.\arabic{figure}}
\renewcommand{\thetable}{A.\arabic{table}}

\section{Details of the Basic Setup}
\label{app:baseline}

In this appendix, we provide a more detailed exposition of our basic analytical framework. For readability, we restate some of the definitions and equations presented in the main text here.

Consider a setting where the researcher studies the average treatment effect (ATE) of binary treatment $Z\in\{0,1\}$ on outcome $Y$. They plan a full randomized experiment with sample size $N_{f}$ on a simple random sample from a finite population: $n_{f1}$ subjects randomly assigned to the treatment $(Z=1)$, $n_{f0}=N_{f}-n_{f1}$ in control $(Z=0)$. Beforehand, they have data from a ``pilot'' study -- another randomized experiment with the same treatment and outcome variable, but on a separate random sample of $N_p$ subjects from the same population with $n_{p1}$ subjects randomly assigned $Z=1$ and the remaining $n_{p0}=N_{p}-n_{p1}$ assigned $Z=0$. Note that, despite the terminology, the setup encompasses a scenario where researchers use results from previously published experiments resembling the proposed study to conduct power analysis, where $N_{p}$ is interpreted as the effective sample size from previous studies.

Researchers often use pilot data for power analysis before the full study. Despite the availability of complex tools \citep[e.g.,][]{green2016simr,BlaCooCopHum2019}, we focus on the widely used textbook two-sample t-test power analysis with the asymptotic normal reference distribution. Suppose they test against the zero Average Treatment Effect (ATE) via a two-sided t-test in the full experiment, letting $\alpha$ and $\beta$ be the probabilities of type-I and type-II errors, respectively, the \textit{(true) power} of the full
experiment $\psi$ is:

\begin{equation}
\psi\equiv\ 1-\beta\ =\ 1-\Phi\left(\Phi^{-1}\left(1-\frac{\alpha}{2}\right)-\frac{\tau}{\sqrt{\frac{S_{0}^{2}}{n_{f0}}+\frac{S_{1}^{2}}{n_{f1}}}}\right)+\Phi\left(-\Phi^{-1}\left(1-\frac{\alpha}{2}\right)-\frac{\tau}{\sqrt{\frac{S_{0}^{2}}{n_{f0}}+\frac{S_{1}^{2}}{n_{f1}}}}\right),\label{app:eq:power_gen}
\end{equation}

where $\Phi(\cdot)$ the standard normal cumulative distribution function (CDF) , $\tau$ the true ATE, $S_{1}^{2}\equiv\V(Y\mid Z=1)$, $S_{0}^{2}\equiv\V(Y\mid Z=0)$, and $\V(\centerdot)$ denotes variance.

We make two simplifying assumptions. First, treatment and control groups have
equal sizes, the allocation most frequently adopted at the design stage.
Second, the outcome variance is constant across groups, which is also common
in study planning. Appendix \ref{app:Decomposition-of-the} shows that power
estimation bias stems mainly from imprecise estimation of $\tau$, rather than
of $\sigma$, so differing group standard deviations produce similar patterns.

\setcounter{assumption}{0}
\begin{assumption}\label{app:as:equal-assignment}
(equal treatment allocation) $N_{d}/2=n_{d1}=n_{d0}$, $d\in\{f,p\}$
\end{assumption}

\begin{assumption}\label{app:as:const-out-var}
(constant outcome variance) $\sigma^{2}\equiv S_{1}^{2}=S_{0}^{2}$
\end{assumption}
\setcounter{assumption}{3}

We do not yet impose a parametric form on the outcome distribution. Our sampling framework follows \citet[p.~282]{ONe2014}: finite population values are iid conditional on the underlying superpopulation distribution, while subjects are sampled without replacement from the realized finite population. Thus, sampling draws are dependent conditional on that finite population. Our moment calculations hold the superpopulation distribution fixed and account for randomness in both the finite population drawn from it and the study sample drawn from that population.

Under these assumptions, the power of the full experiment $\psi$ depends only on three parameters: the size of the test $\alpha$, intended full sample size $N_f$, and the \textit{standardized effect size} $\taustd$, defined as the true ATE scaled to the standard deviation of the outcome, $\taustd\equiv\tau/\sigma$. Equation~\eqref{app:eq:power_gen} simplifies to

\begin{equation}
\psi\ =\ 1-\Phi\l(\Phi^{-1}\l(1-\frac{\alpha}{2}\r)-\frac{\taustd\sqrt{N_{f}}}{2}\r)+\Phi\l(-\Phi^{-1}\l(1-\frac{\alpha}{2}\r)-\frac{\taustd\sqrt{N_{f}}}{2}\r).\label{app:eq:power}
\end{equation}

Of the three parameters in equation~\eqref{app:eq:power}, two are \textit{design parameters} the researchers in theory have control of: $\alpha$, conventionally set at the level of $\alpha=0.05$, and $N_f$, chosen under the cost or logistical constraints. The third parameter, $\taustd$, is \textit{empirical}, whose true value exists independently of the research design.

A common way to calculate power via equation~\eqref{app:eq:power} is to estimate $\taustdhat$ from a pilot experiment, then plug this estimate, plus known $\alpha$ and $N_f$, into the equation. Thus, the power analysis uses the following plug-in estimator:
\begin{equation}
\hat{\psi}\ =\ 1-\Phi\l(\Phi^{-1}\l(1-\frac{\alpha}{2}\r)-\frac{\taustdhat\sqrt{N_{f}}}{2}\r)+\Phi\l(-\Phi^{-1}\l(1-\frac{\alpha}{2}\r)-\frac{\taustdhat\sqrt{N_{f}}}{2}\r),\label{app:eq:power_est}
\end{equation}
where $\taustdhat=\hat{\tau}/\hat{\sigma}$, such that
\begin{eqnarray}
\hat{\tau}\ =\ \frac{\sum YZ}{n_{p1}}-\frac{\sum Y(1-Z)}{n_{p0}},\quad\hat{\sigma}\ =\ \sqrt{\frac{s_{p1}^2+s_{p0}^2}{2}},\label{app:eq:tausigest}
\end{eqnarray}
Here, $s_{p1}^2=\big[\sum Y^2Z-(\sum YZ)^2/n_{p1}\big]/(n_{p1}-1)$ and $s_{p0}^2=\big[\sum Y^2(1-Z)-(\sum Y(1-Z))^2/n_{p0}\big]/(n_{p0}-1)$ are the sample outcome variances within the pilot's treatment and control groups, respectively. All summations and sample sizes refer to the pilot sample.

Another use of equation~\eqref{app:eq:power} is calculating the full experiment's MRSS -- the smallest sample size for the desired power $\psi$. Omitting the smaller tail probability\footnote{The term is strictly bounded from above by $\alpha/2$.} in equation~\eqref{app:eq:power}, the approximate sample-size requirement for attaining power $\psi$ is:
\begin{equation}
N_{f}\ \geq\ \frac{4\left[\Phi^{-1}\left(1-\frac{\alpha}{2}\right)-\Phi^{-1}\left(1-\psi\right)\right]^{2}}{\taustd^{2}},\label{app:eq:mrss}
\end{equation}

$MRSS$ is the smallest integer $N_{f}$ satisfying this inequality~\eqref{app:eq:mrss}. Since $\psi$ is a researcher-set \textit{design parameter}, conventionally at $\psi=.8$, the \textit{MRSS estimation} adopts a plug-in estimator:
\begin{equation}
\widehat{MRSS}\ =\ \Bigg\lceil\frac{4\left[\Phi^{-1}\left(1-\frac{\alpha}{2}\right)-\Phi^{-1}\left(1-\psi\right)\right]^{2}}{\taustdhat^{2}}\Bigg\rceil,\label{app:eq:mrss_est}
\end{equation}
with $\taustdhat=\hat{\tau}/\hat{\sigma}$ from equation~\eqref{app:eq:tausigest}.

Alternatively, to retain both tails, we solve the following inequality for $N_f$:
\[
1-\Phi\left(\Phi^{-1}\left(1-\frac{\alpha}{2}\right)-\frac{\taustdhat\sqrt{N_f}}{2}\right)
+\Phi\left(-\Phi^{-1}\left(1-\frac{\alpha}{2}\right)-\frac{\taustdhat\sqrt{N_f}}{2}\right)\geq\psi.
\]
Using $1-\Phi(x)=\Phi(-x)$, we can rewrite this as
\[
\Phi\left(\frac{\taustdhat\sqrt{N_f}}{2}-\Phi^{-1}\left(1-\frac{\alpha}{2}\right)\right)
+\Phi\left(-\frac{\taustdhat\sqrt{N_f}}{2}-\Phi^{-1}\left(1-\frac{\alpha}{2}\right)\right)\geq\psi.
\]
Let $d_{\alpha,\psi}>0$ satisfy
\[
\Phi\left(d_{\alpha,\psi}-\Phi^{-1}\left(1-\frac{\alpha}{2}\right)\right)
+\Phi\left(-d_{\alpha,\psi}-\Phi^{-1}\left(1-\frac{\alpha}{2}\right)\right)=\psi.
\]
The left-hand side is strictly increasing in $d_{\alpha,\psi}>0$, so the solution is unique for $\alpha<\psi<1$. Given $\alpha$ and $\psi$, it can be obtained numerically once and does not depend on the pilot estimate. At the threshold,
\[
\left(\frac{\taustdhat\sqrt{N_f^*}}{2}\right)^2=d_{\alpha,\psi}^{\,2}.
\]
Solving for $N_f^*$ and rounding up gives
\begin{equation}
\widehat{MRSS}_{\mathrm{full}}
=\left\lceil\frac{4d_{\alpha,\psi}^{\,2}}{\taustdhat^2}\right\rceil.
\label{app:eq:mrss-full}
\end{equation}
When $\taustdhat=0$, power remains at $\alpha$, so no finite sample size reaches a target above $\alpha$. The approximation in Equation~\eqref{eq:mrss_est} replaces $d_{\alpha,\psi}$ with $\Phi^{-1}\left(1-\frac{\alpha}{2}\right)-\Phi^{-1}(1-\psi)$.

A power calculation therefore involves three components: the standardized
effect size $\taustd$, the sample size $N_f$, and the power $\psi$. Fixing
any two determines the third. Fixing $\taustd$ and $N_f$ gives the
conventional power calculation, equation~\eqref{app:eq:power}. Fixing
$\taustd$ and $\psi$ gives the Minimum Required Sample Size (MRSS)
calculation, equation~\eqref{app:eq:mrss}. Fixing $N_f$ and $\psi$ instead
gives the Minimum Detectable Effect Size (MDES) calculation: the smallest
standardized effect a design of size $N_f$ can detect at power $\psi$,
obtained by solving equation~\eqref{app:eq:power} for $\taustd$ rather than
for $\psi$ or $N_f$,
\begin{equation}
\taustd^{MDES}\ =\ \frac{2\left(\Phi^{-1}\left(1-\frac{\alpha}{2}\right)-\Phi^{-1}\left(1-\psi\right)\right)}{\sqrt{N_{f}}}.\label{app:eq:mdes}
\end{equation}
Unlike the power and MRSS calculations, MDES requires no effect-size input
at all: $\alpha$, $\psi$, and $N_f$ are all design parameters the
researcher already controls.

Before we examine the statistical properties of the power and MRSS estimators (equations~\eqref{app:eq:power_est} and \eqref{app:eq:mrss_est}), some general discussion is helpful. Noting that both estimators are non-linear functions of $\taustdhat$, the ratio of an unbiased estimator $\hat{\tau}$
to a nearly unbiased estimator $\hat{\sigma}$, by standard sampling theory (see Appendix~\ref{app:powerestbias} for more details),
\begin{eqnarray}
\E[\hat{\tau}]\ =\ \tau,\quad\V[\hat{\tau}]\ =\ \frac{4\sigma^{2}}{N_{p}},\quad\frac{\hat{\tau}-\tau}{2\sigma/\sqrt{N_{p}}}\stackrel{d}{\longrightarrow}\cN(0,1)\ \text{as}\ N_{p}\to\infty,\label{app:eq:std_sampling}
\end{eqnarray}
and
\begin{eqnarray*}
\E[\hat{\sigma}^{2}]\ =\ \sigma^{2},\quad\V[\hat{\sigma}^{2}]\ =\ \frac{1}{N_{p}}\l(\kappa-\frac{N_{p}-6}{N_{p}-2}\sigma^{4}\r),\quad\frac{\hat{\sigma}^{2}}{\sigma^{2}}\stackrel{\text{approx.}}{\sim}\frac{\chi^{2}(\nu)}{\nu}\ \text{as}\ N_{p}\to\infty,
\end{eqnarray*}
where $\kappa=(\kappa_1+\kappa_0)/2$, $\kappa_z=\E[(Y(z)-\E[Y(z)])^{4}]$ is the fourth central moment of the potential outcome under $z\in\{0,1\}$, and $\nu=\frac{2\sigma^{4}}{\V[\hat{\sigma}^{2}]}$. The variance formula and chi-square approximation assume finite fourth moments.

To obtain these results, we apply the sample-variance moment formulas in \citet{ONe2014} separately to the treatment and control groups in the pilot, each of size $N_p/2$. Because $\hat{\sigma}^2=(s_{p1}^2+s_{p0}^2)/2$, its expectation is the average of the two expectations. Under the superpopulation model, the two sample variances have zero covariance, so its variance is one quarter of the sum of their variances. The chi-square approximation matches the resulting mean and variance.

These properties establish the consistency of $\hat{\psi}$ and, when $\taustd\neq0$, the unrounded MRSS calculation as $N_p\to\infty$. They do not, however, ensure additional desirable characteristics. Even unbiased input estimates may not yield unbiased power or MRSS calculations, because these calculations are nonlinear transformations of the inputs. Such small-sample biases are particularly problematic, as pilot study sample sizes ($N_p$) tend to be relatively small in most empirical settings.

\raggedbottom
\section{Proofs for Power Calculation Results}
\label{app:power-proof}
\label{app:powerproof}

In this appendix, we provide our proof of Proposition~\ref{prop:power} and the key statistical properties presented in the main text.

\subsection{Proof of Proposition~\ref{prop:power}}
\label{app:prop1proof}

Note that $\hat{\psi}\ =\ 1-\Phi\l(\Phi^{-1}\l(1-\frac{\alpha}{2}\r)-\frac{\taustdhat\sqrt{N_{f}}}{2}\r)+\Phi\l(-\Phi^{-1}\l(1-\frac{\alpha}{2}\r)-\frac{\taustdhat\sqrt{N_{f}}}{2}\r)$. We work on the second term $\Phi\l(\Phi^{-1}\l(1-\frac{\alpha}{2}\r)-\frac{\taustdhat\sqrt{N_{f}}}{2}\r)$, as the proof for the third term follows similarly.

We expand $\Phi\l(\Phi^{-1}\l(1-\frac{\alpha}{2}\r)-\frac{\taustdhat\sqrt{N_{f}}}{2}\r)$ into a Taylor series around the true $\taustd$,

\begin{align*}
\Phi\l(\Phi^{-1}\l(1-\frac{\alpha}{2}\r)-\frac{\taustdhat\sqrt{N_{f}}}{2}\r)\approx & \Phi\l(\Phi^{-1}\l(1-\frac{\alpha}{2}\r)-\frac{\tau_{std}\sqrt{N_{f}}}{2}\r)\\
 & -\frac{1}{\left(\frac{2}{\sqrt{N_{f}}}\right)}\phi\l(\Phi^{-1}\l(1-\frac{\alpha}{2}\r)-\frac{\tau_{std}\sqrt{N_{f}}}{2}\r)\l(\taustdhat-\tau_{std}\r)\\
 & +\frac{1}{2\left(\frac{2}{\sqrt{N_{f}}}\right)^{2}}\phi^{'}\l(\Phi^{-1}\l(1-\frac{\alpha}{2}\r)-\frac{\tau_{std}\sqrt{N_{f}}}{2}\r)\l(\taustdhat-\tau_{std}\r)^{2}
\end{align*}
where $\Phi(\centerdot)$ is the standard normal CDF, $\phi(\centerdot)$ the standard normal probability distribution function (PDF), and $\phi^{'}(\centerdot)$ the first derivative of the standard normal PDF.

We apply the expectation on both sides and get

\begin{align*}
\mathbb{E}\left\{ \Phi\l(\Phi^{-1}\l(1-\frac{\alpha}{2}\r)-\frac{\taustdhat\sqrt{N_{f}}}{2}\r)\right\} \approx & \Phi\l(\Phi^{-1}\l(1-\frac{\alpha}{2}\r)-\frac{\tau_{std}\sqrt{N_{f}}}{2}\r)\\
 & -\frac{1}{\left(\frac{2}{\sqrt{N_{f}}}\right)}\phi\l(\Phi^{-1}\l(1-\frac{\alpha}{2}\r)-\frac{\tau_{std}\sqrt{N_{f}}}{2}\r)\mathbb{E}\l(\taustdhat-\tau_{std}\r)\\
 & +\frac{1}{2\left(\frac{2}{\sqrt{N_{f}}}\right)^{2}}\phi^{'}\l(\Phi^{-1}\l(1-\frac{\alpha}{2}\r)-\frac{\tau_{std}\sqrt{N_{f}}}{2}\r)\mathbb{E}\l(\taustdhat-\tau_{std}\r)^{2}
\end{align*}

The first- and second-order terms may remain nonzero after taking expectations. The first-order term depends on $\E[\taustdhat]-\taustd$, while the second-order term depends on
\[
\E[(\taustdhat-\taustd)^2]
=\V(\taustdhat)+\big(\E[\taustdhat]-\taustd\big)^2.
\]
If we instead treat $\sigma$ as known and use $\taustdhat=\hat{\tau}/\sigma$, the first-order term vanishes, but the second-order term generally remains nonzero:
\[
\frac{N_f}{2N_p}\,\phi'\!\left(\Phi^{-1}(1-\alpha/2)-\frac{\taustd\sqrt{N_f}}{2}\right).
\]

Similarly, expanding the third term around the true $\taustd$ gives another second-order term. Combining the second-order terms from both expansions gives the following approximation to their combined effect on the bias of the full power calculation:
\begin{align*}
&-\frac{1}{2\left(\frac{2}{\sqrt{N_{f}}}\right)^{2}}\phi^{\prime}\l(\Phi^{-1}\l(1-\frac{\alpha}{2}\r)-\frac{\taustd\sqrt{N_{f}}}{2}\r)\mathbb{E}\l(\taustdhat-\taustd\r)^{2}\\
&\quad+\frac{1}{2\left(\frac{2}{\sqrt{N_{f}}}\right)^{2}}\phi^{\prime}\l(-\Phi^{-1}\l(1-\frac{\alpha}{2}\r)-\frac{\taustd\sqrt{N_{f}}}{2}\r)\mathbb{E}\l(\taustdhat-\taustd\r)^{2}.
\end{align*}
If $\sigma$ is known and $\taustdhat=\hat{\tau}/\sigma$, then $\mathbb{E}(\taustdhat-\taustd)^2=4/N_p$, and the sum of the second-order terms simplifies to
\[
\frac{N_f}{2N_p}\left[ -\phi^{\prime}\l(\Phi^{-1}\l(1-\frac{\alpha}{2}\r)-\frac{\taustd\sqrt{N_f}}{2}\r)+\phi^{\prime}\l(-\Phi^{-1}\l(1-\frac{\alpha}{2}\r)-\frac{\taustd\sqrt{N_f}}{2}\r)\right].
\]
The two terms do not generally cancel. Thus, Proposition~\ref{prop:power} holds for both the approximate power function in Equation~\eqref{eq:power_est_approx} and the exact two-sided power function in Equation~\eqref{eq:power_est}.

\subsection{Properties of the Plug-in Power Estimator}
\label{app:powerestbias}

To derive statistical properties of $\hat\psi$ in equation~\eqref{eq:power_est_approx}, we begin by deriving approximations to the mean and variance of $\taustdhat$, our estimate of the standardized effect size from the pilot data.

We make two simplifying assumptions: (1) the treatment and control groups are
equally sized, so $N_{d}/2=n_{d1}=n_{d0}$, $d\in\{f,p\}$; and (2) the outcome
variance is constant across groups, so $\sigma^{2}\equiv S_{1}^{2}=S_{0}^{2}$.

We distinguish between the sampling of the finite population from the superpopulation and the sampling of subjects for the pilot. Following \citet[p.~282]{ONe2014}, the finite population values are iid conditional on the underlying superpopulation distribution. Subjects are then sampled without replacement from the realized finite population, so the sampling draws are dependent conditional on that finite population. Our moment calculations hold the superpopulation distribution fixed and average over both stages of sampling. We do not yet impose a parametric form on the outcome distribution.

Let $\mu_z=\E[Y(z)]$ denote the superpopulation mean of potential outcomes under $z\in\{0,1\}$, so that $\tau=\mu_1-\mu_0$. Applying the sample-mean moment results in \citet{ONe2014} separately to the pilot treatment and control groups, each of size $N_p/2$, gives $\E[\bar Y_{p1}]=\mu_1$, $\E[\bar Y_{p0}]=\mu_0$, and $\V(\bar Y_{p1})=\V(\bar Y_{p0})=2\sigma^2/N_p$. Averaging over both sampling stages also gives zero covariance between the two sample means.

Recalling that $\hat{\tau}$ is the difference in the estimated sample means, we have
\begin{eqnarray*}
\E[\hat{\tau}_{p}]\ =\ \tau,\quad\V(\hat{\tau}_{p})=\frac{4\sigma^{2}}{N_{p}}.
\end{eqnarray*}
To derive the finite-sample moments of $\taustdhat$, we need an additional distributional assumption. We avoid invoking asymptotic results because $N_p$ is small in many applied settings.

\begin{assumption}
(outcome normality) The superpopulation potential outcome $Y(z)$ is normally distributed for each $z\in\{0,1\}$.
\end{assumption}

Under this assumption, each pilot arm's sample mean is independent of its sample variance \citep{cox1987parameter,huang2017orthogonality}. Together with independence across arms under the superpopulation model, this makes the pair of sample means $(\bar Y_{p1},\bar Y_{p0})$ independent of the pair of sample variances $(s_{p1}^2,s_{p0}^2)$. Since $\hat{\tau}=\bar Y_{p1}-\bar Y_{p0}$ depends only on the sample means, while $\hat{\sigma}=\sqrt{(s_{p1}^2+s_{p0}^2)/2}$ depends only on the sample variances, $\hat{\tau}$ and $\hat{\sigma}$ are independent. Hence,
\begin{align*}
\mathbb{E}[\taustdhat]=\mathbb{E}\left\{ \frac{\hat{\tau}}{\sqrt{\hat{\sigma^{2}}}}\right\}  & =\mathbb{E}[\hat{\tau}]\mathbb{E}\left\{ \frac{1}{\sqrt{\hat{\sigma^{2}}}}\right\} \\
 & =\tau\centerdot\mathbb{E}\left\{ \frac{1}{\sqrt{\hat{\sigma^{2}}}}\right\}
\end{align*}

Under normality, each pilot arm satisfies
\[
\frac{(N_p/2-1)s_{pz}^2}{\sigma^2}\sim\chi^2_{N_p/2-1},\qquad z\in\{0,1\}.
\]
The two quantities are independent, so their sum gives
\[
\frac{(N_p-2)\hat{\sigma}^2}{\sigma^2}
=\frac{(N_p/2-1)(s_{p1}^2+s_{p0}^2)}{\sigma^2}
\sim\chi^2_{N_p-2}.
\]
Consequently,
\[
\sqrt{\frac{N_p-2}{\sigma^2}}\,\hat{\sigma}\sim\chi_{N_p-2},\qquad
\sqrt{\frac{\sigma^2}{N_p-2}}\,\frac{1}{\hat{\sigma}}
\sim\operatorname{Inv}\text{-}\chi_{N_p-2}.
\]

Using the approximation for the expectation of the inverse-chi distribution in \citet[Appendix~A.6]{lee2012bayesian}, when $N_p>7$,
\begin{align*}
\mathbb{E}\sqrt{\frac{\sigma^{2}}{N_{p}-2}}\centerdot\frac{1}{\sqrt{\hat{\sigma^{2}}}} & \approx\sqrt{\frac{1}{N_{p}-\frac{7}{2}}}
\end{align*}
Hence,
\begin{align}
\mathbb{E}\left[\frac{\hat{\tau}}{\sqrt{\hat{\sigma^{2}}}}\right] & \approx\frac{\tau\sqrt{\frac{N_{p}-2}{\sigma^{2}}}}{\sqrt{N_{p}-\frac{7}{2}}}\nonumber \\
 & =\frac{\tau}{\sigma}\sqrt{1+\frac{3}{2N_{p}-7}},\qquad N_p>7.\label{eq:taustdhat_e}
\end{align}
Thus, for $N_p>7$, $\taustdhat$ is biased away from zero when $\taustd\neq0$. However, the bias is small even for a moderately sized pilot and decreases as the pilot size increases.

Next, we consider the variance of $\taustdhat$. Note that
\begin{align*}
\mathbb{E}\left[\frac{\hat{\tau}}{\sqrt{\hat{\sigma}^{2}}}-\mathbb{E}\frac{\hat{\tau}}{\sqrt{\hat{\sigma}^{2}}}\right]^{2} & =\mathbb{E}\left[\frac{\hat{\tau}^{2}}{\hat{\sigma}^{2}}-\mathbb{E}^{2}\frac{\hat{\tau}}{\sqrt{\hat{\sigma}^{2}}}\right]\\
 & =\mathbb{E}\left[\frac{\hat{\tau}^{2}}{\hat{\sigma}^{2}}\right]-\left(\mathbb{E}\frac{\hat{\tau}}{\sqrt{\hat{\sigma}^{2}}}\right)^{2}\\
 & =\mathbb{E}\left[\hat{\tau}^{2}\right]\mathbb{E}\left[\frac{1}{\hat{\sigma}^{2}}\right]-\left(\mathbb{E}\frac{\hat{\tau}}{\sqrt{\hat{\sigma}^{2}}}\right)^{2}\\
 & \approx\mathbb{E}\left[\hat{\tau}^{2}\right]\mathbb{E}\left[\frac{1}{\hat{\sigma}^{2}}\right]-\frac{\tau^{2}}{\sigma^{2}}\left(1+\frac{3}{2N_{p}-7}\right)
\end{align*}
Since $\frac{(N_p-2)\hat{\sigma}^2}{\sigma^2}\sim\chi^2_{N_p-2}$,
we have $\frac{\sigma^2}{(N_p-2)\hat{\sigma}^2}\sim\operatorname{Inv}\text{-}\chi^2_{N_p-2}$.
Hence,
\[
\mathbb{E}\left[\frac{1}{\hat{\sigma^{2}}}\right]=\frac{N_{p}-2}{N_{p}-4}\centerdot\frac{1}{\sigma^{2}},\qquad N_p>4.
\]
Further,
\begin{align*}
\mathbb{E}\left[\hat{\tau}^{2}\right] & =var(\hat{\tau})+\tau^{2}\\
 & =\frac{4\sigma^{2}}{N_{p}}+\tau^{2}
\end{align*}
Thus,
\begin{align}
\mathbb{V}\left[\taustdhat\right] & \approx\left(\frac{4\sigma^{2}}{N_{p}}+\tau^{2}\right)\left(\frac{N_{p}-2}{N_{p}-4}\centerdot\frac{1}{\sigma^{2}}\right)-\frac{\tau^{2}}{\sigma^{2}}\left(1+\frac{3}{2N_{p}-7}\right)\nonumber \\
 & =\frac{4(N_{p}-2)}{N_p(N_{p}-4)}+\frac{\tau^{2}}{\sigma^{2}}\frac{N_{p}-2}{(N_{p}-4)(2N_{p}-7)},\qquad N_p>7.\label{eq:taustdhat_v}
\end{align}

Thus, $\E[\taustdhat]$ and $\V[\taustdhat]$ are given by equations~\eqref{eq:taustdhat_e}~and~\eqref{eq:taustdhat_v},
respectively. While we could in theory continue the derivation with
these results, we instead opt to ignore the sampling variability of
$\hat{\sigma}^{2}$ for simplicity, effectively assuming $\taustdhat=\hat{\tau}/\sigma$.
This can be justified for two reasons. First, as noted above, $\E[\taustdhat]$
is approximately unbiased unless $N_{p}$ is very small. Second, the variance approximation above exceeds $\V(\hat{\tau}/\sigma)=4/N_p$, since
\[
\mathbb{V}\left[\taustdhat\right]-\mathbb{V}\left[\frac{\hat{\tau}}{\sigma}\right]\approx\frac{4}{N_{p}}\centerdot\left(\frac{2}{N_{p}-4}\right)+\taustd^{2}\frac{N_{p}-2}{(N_{p}-4)(2N_{p}-7)}>0
\]
for $N_p>7$.

Now, define the random variable $x=1.96-\frac{\taustdhat\sqrt{N_{f}}}{2}$
and scalar $x_{true}=1.96-\frac{\taustd\sqrt{N_{f}}}{2}$, we get
$\hat{\psi}\approx1-\Phi(x)$, where
\[
x\sim\mathcal{N}\left(1.96-\frac{\taustd}{2}\sqrt{N_{f}},\frac{N_{f}}{N_{p}}\right)
\]
Since the normal CDF has no elementary closed form, we use the following piecewise quadratic approximation to examine how its curvature affects the bias of the power calculation \citep{shah1985simpler}:

\[
\Phi(z)\approx\begin{cases}
0 & z\leq-2.6\\
0.01 & -2.6<z\leq-2.2\\
0.5-\frac{-4.4z-z^{2}}{10} & -2.2<z\leq0\\
\frac{4.4z-z^{2}}{10}+0.5 & 0<z\leq2.2\\
0.99 & 2.2<z\leq2.6\\
1 & z>2.6
\end{cases}
\]
Hence, for a random variable $x$,

\begin{align}
\mathbb{E}\left[\Phi\left(x\right)\right] & \approx0.01\times\int_{-2.6}^{-2.2}p(x)dx+\int_{-2.2}^{0}\left[0.5-\frac{-4.4x-x^{2}}{10}\right]p(x)dx\nonumber \\
 & +\int_{0}^{2.2}\left[\frac{4.4x-x^{2}}{10}+0.5\right]p(x)dx+0.99\times\int_{2.2}^{2.6}p(x)dx+\int_{2.6}^{+\infty}p(x)dx\label{eq:phi_x_approx}
\end{align}
where $p(x)$ is the probability density function for random variable
$x$.

The approximate form of $\E[\hat{\psi}]$ allows us to investigate
the likely behavior of the bias of the estimator in several scenarios:
\begin{enumerate}
\item If the density function of $x$, $p(x)$ is mostly to the left of
$-2.2$, $\mathbb{E}\Phi\left(x\right)\approx0.01$, and $\Phi\left(x_{true}\right)\approx0.01$,
and the bias would be small.
\item If the density function of $x$, $p(x)$ is mostly concentrated between$-2.2$
and $0$, then
\[
\mathbb{E}\left[\Phi\left(x\right)\right]\approx0.5-\frac{-\mathbb{E}\left[4.4x\right]-\mathbb{E}\left[x^{2}\right]}{10}
\]
while
\[
\Phi\left(x_{true}\right)\approx0.5-\frac{-4.4x_{true}-x_{true}^{2}}{10}
\]
the bias of the power would approximately be
\begin{align*}
\left[1-\mathbb{E}\left[\Phi\left(x\right)\right]\right]-\left[1-\Phi\left(x_{true}\right)\right] & \approx\frac{x_{true}^{2}-\mathbb{E}\left[x^{2}\right]}{10}\\
 & =-\frac{var\left(x\right)}{10}\\
 & =-\frac{N_{f}}{10\centerdot N_{p}}
\end{align*}
\item If the density function of $x$, $p(x)$ is mostly concentrated between
$0$ and $2.2$, then
\[
\mathbb{E}\left[\Phi\left(x\right)\right]\approx\frac{4.4\mathbb{E}\left[x\right]-\mathbb{E}\left[x^{2}\right]}{10}+0.5
\]
while
\[
\Phi\left(x_{true}\right)\approx\frac{4.4x_{true}-x_{true}^{2}}{10}+0.5
\]
and the bias of the power would approximately be
\begin{align*}
\left[1-\mathbb{E}\left[\Phi\left(x\right)\right]\right]-\left[1-\Phi\left(x_{true}\right)\right] & \approx\frac{\mathbb{E}\left[x^{2}\right]-x_{true}^{2}}{10}\\
 & =\frac{var\left(x\right)}{10}\\
 & =\frac{N_{f}}{10\centerdot N_{p}}
\end{align*}
\item If the density function of $x$, $p(x)$ is mostly to the right of
$2.2$,$\mathbb{E}\left[\Phi\left(x\right)\right]\approx0.99$,
and $\Phi\left(x_{true}\right)\approx0.99$, and the bias would be
small.
\end{enumerate}
These observations allow us to make the following conclusions about
the bias of $\hat{\psi}$:
\begin{itemize}
\item For a positive standardized treatment effect, increasing the full-experiment sample size lowers $x_{true}$, but also increases the dispersion of $x$. Bias is small when both $x_{true}$ and most of the distribution of $x$ lie sufficiently far below zero, so that both true and estimated power are close to one.
\item If the true standardized treatment effect is quite large, $x_{true}=1.96-\frac{\taustd}{2}\sqrt{N_{f}}$
would be quite small as well. $p(x)$ would be mostly to the left
of $-2.2$, the bias for power estimation would be small.
\item When most of the distribution of $x$ lies within either quadratic segment, the approximation gives an absolute bias of $N_f/(10N_p)$. Thus, increasing the full-experiment sample size relative to the pilot size increases absolute bias when this approximation remains applicable.
\item Given the size of the pilot and the intended full experiment, the
direction of the bias could be easily flipped even though there is
only a small difference in the true standardized treatment effect.
This is because the direction of the bias all depends where $p(x)$
is more heavily distributed, whether on the negative part or on the
positive part.
\end{itemize}

\section{Monte Carlo Details and Additional Simulation Results}
\label{app:power-simulation}
\label{app:power-grids}
\label{sec:power}

\subsection{Details of the Monte Carlo Study}

To study the small-sample properties of $\widehat{\psi}$ in equation~\eqref{eq:power_est}, we simulate repeated sampling from various data-generating processes (DGPs) that match empirical political science scenarios. We vary three key parameters: standardized effect $\taustd\in [0,1]$, pilot size $N_p\in \{50, 250, 450, 650\}$, and full-experiment size $N_f\in \{100, 500, 900, 1300\}$ -- all aligned with common political science applications. We assess the estimator's bias and standard error via 1,000 Monte Carlo draws.

\paragraph*{Simulation Procedure.}
For each $\taustd$, $N_p$, $N_f$ combination, we run this Monte Carlo experiment:

\begin{enumerate}
\item Simulate the pilot: Draw $\frac{N_{p}}{2}$ treatment-group $Y$ values from $\mathcal{N}(\tau,4^{2})$, and $\frac{N_{p}}{2}$ control-group values from $\mathcal{N}(0,4^{2})$, where $\taustd=\tau/4$.
\item Compute the difference-in-means treatment effect estimator $\hat{\tau}$.
\item Estimate treatment/control sample variances of the outcome: $\widehat{S_{1}^{2}}$ and $\widehat{S_{0}^{2}}$.
\item Calculate power via a plug-in estimator based on equation~\eqref{eq:power}, $\alpha=0.05$, $n_{f0}=n_{f1}=N_{f}/2$:
\[
\widehat{\psi}=1-\Phi\left(1.96-\frac{\hat{\tau}}{\sqrt{\frac{\hat{S}_{1}^{2}}{n_{f1}}+\frac{\hat{S}_{0}^{2}}{n_{f0}}}}\right)+\Phi\left(-1.96-\frac{\hat{\tau}}{\sqrt{\frac{\hat{S}_{1}^{2}}{n_{f1}}+\frac{\hat{S}_{0}^{2}}{n_{f0}}}}\right).
\]
\item Repeating Steps 1 to 4 for 1,000 times to estimate bias and standard error.
\end{enumerate}

The results are presented in Figures~\ref{fig:power-bias} and~\ref{fig:power-sd} in the main text.

\subsection{Bias Correction Methods}
\label{app:biascorrection}

To fully illustrate the point that the bias for Equation \eqref{eq:power_est_approx}
cannot be corrected due to our ignorance of the local convexity and
local concavity in the neighborhood of the equation around the true
$\tau$, we have tried several conventional bias correction methods
on power estimation. Our simulation results show that none of these
bias correction methods work in this setting.

\begin{figure}
\begin{centering}
\includegraphics[width=1\textwidth]{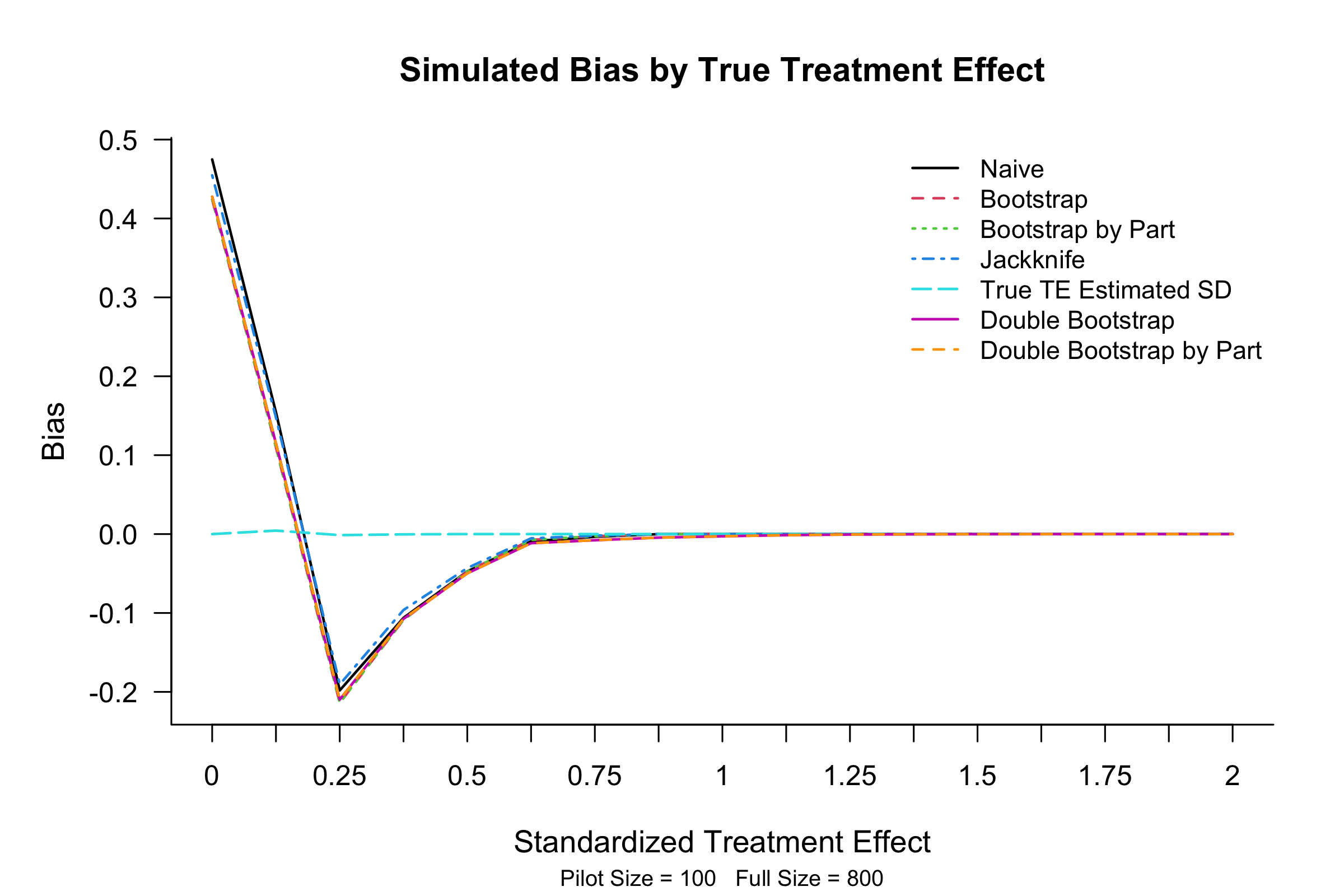}
\par\end{centering}
\caption{Comparison of the Bias Correction Techniques Applied to the Power
Estimator. The results show that none of the techniques examined uniformly
reduces bias relative to the naive uncorrected estimator. (The light
blue dashed line represents the true-$\tau$
estimator where the true effect size (but not the standard deviation)
is known to the researcher.) }
\label{fig:bias-correction-1}
\end{figure}

Figure \ref{fig:bias-correction-1} compares the bias of bias-corrected
estimators with the bias of the naive estimator when true $\tau$
changes from $0$ to $8$. In this simulation, we specify $\sigma=4$,
so equivalently the standardized treatment effects range from $0$
to $2$. The pilot size is set at $N_{p}=100$, and the full size
is set at $N_{f}=800$, a very common scenario for political scientists.
We repeat the sampling process by $1,000$ times to obtain the simulated
bias.

In Figure \ref{fig:bias-correction-1}, the solid black curve depicts
the simulated bias for the naive power estimator. Consistent
with our simulations in Figure \ref{fig:power-bias}, the bias looks
like a check sign. We over-estimate the power when the treatment effect
is smaller, but under-estimate the power when the treatment effect
gets larger. Yet, the bias approaches zero when the treatment effect
is sufficiently large.

The red dashed line and green dotted line record the bias for two
versions of estimators obtained from bootstrapping bias correction
method \citep{tibshirani1993introduction}. Despite a slight improvement
in the cases when $\taustd<0.25$, the bias is essentially identical, if
not slightly larger, when $\taustd>0.25$. As a result, the bootstrapping
methods we have tried fail to universally reduce the bias across the
treatment effects examined.

The blue dashed line, the purple solid line and the orange dashed
line show the bias for a jackknife bias corrected estimator, and two
versions of double bootstrap bias correction estimators \citep{tibshirani1993introduction}.
Similar to the case for the bootstrap bias correction method, none
of these estimators uniformly reduces the bias.

The light blue dashed line, on the other hand, is a true-$\tau$ power
estimator where we assume the researchers know the true treatment
effect, but need to estimate the standard deviation from the pilot
study. Thus, the researcher plugs the true treatment effect and the
estimated standard deviation into Equation \eqref{eq:power_est_approx}
to obtain her power estimation. This setting is not realistic, but
it isolates the effect of estimating the standard deviation. In this
simulation, the true-$\tau$ estimator has little bias compared with
the naive estimator.

\subsection{Decomposition of the Standardized Effect $\hat{\tau}_{std}$}
\label{app:Decomposition-of-the}

To further study whether it is $\hat{\tau}$, the estimated treatment
effect, or $\hat{\sigma}$, the estimated standard deviation of the
outcome, that drives the bias in $\hat\psi$, we conduct the following two simulation studies.
For each study, we use both the normal outcome DGP used in
Section \ref{sec:power} and a scaled student-t DGP with three degrees of freedom.

\paragraph*{Simulation Procedure with True $\sigma$.}

\begin{figure}
\begin{centering}
\includegraphics[width=0.8\textwidth]{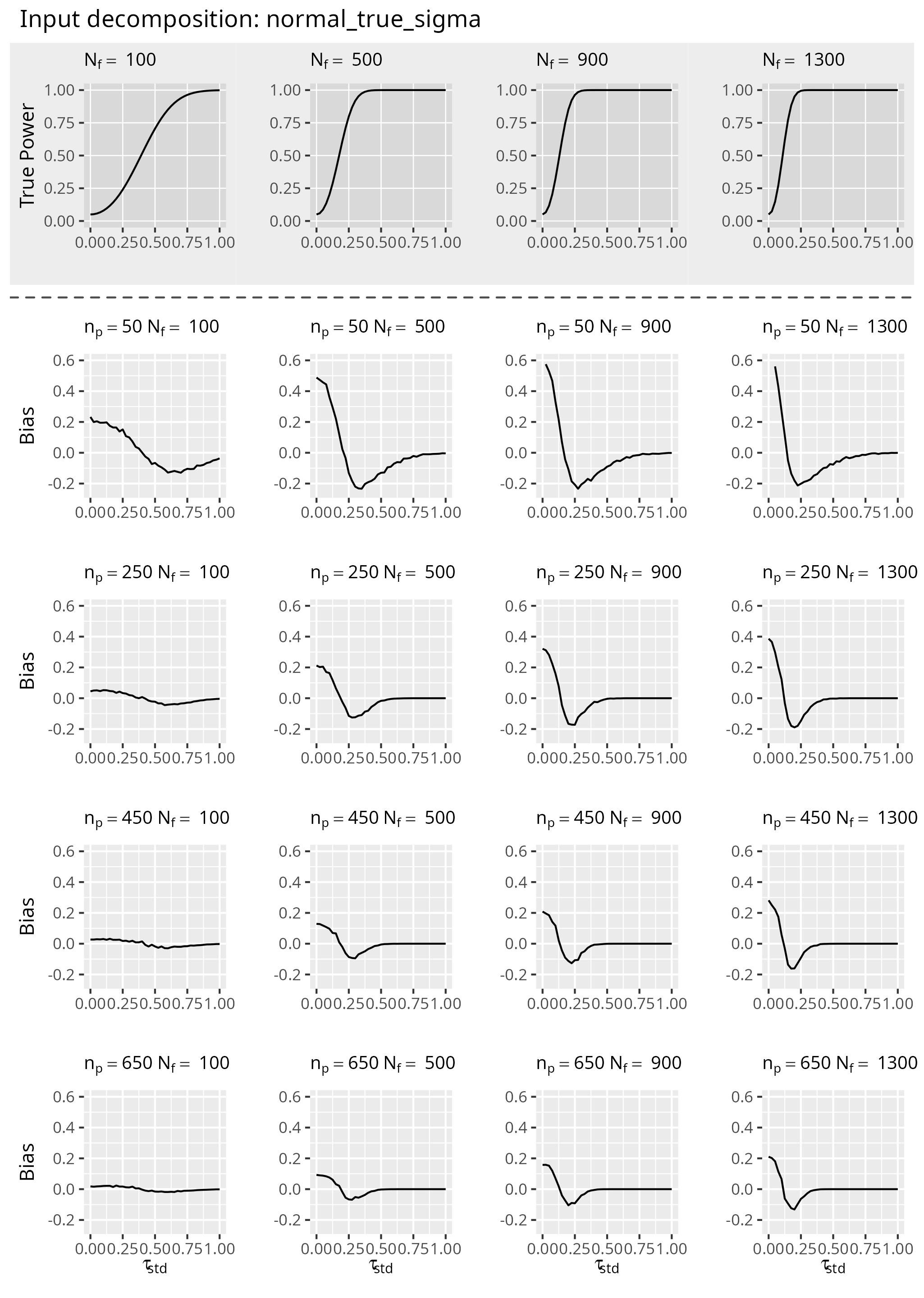}
\par\end{centering}
\caption{Simulated Bias by True Standardized Treatment Effect with Knowledge
of True $\sigma$. The top row of plots present the true power for
each full experiment sample size as a function the standardized effect
size. The remaining plots show Monte Carlo estimates of the bias of
the power estimator on the vertical axis for a given pilot sample
size (row), full experiment sample size (column) and the standardized
effect size (horizontal axis in each plot). The outcome is generated
according to a normal distribution.}
\label{fig:powerbiassim-normal-true-sigma}
\end{figure}

\begin{figure}
\begin{centering}
\includegraphics[width=0.8\textwidth]{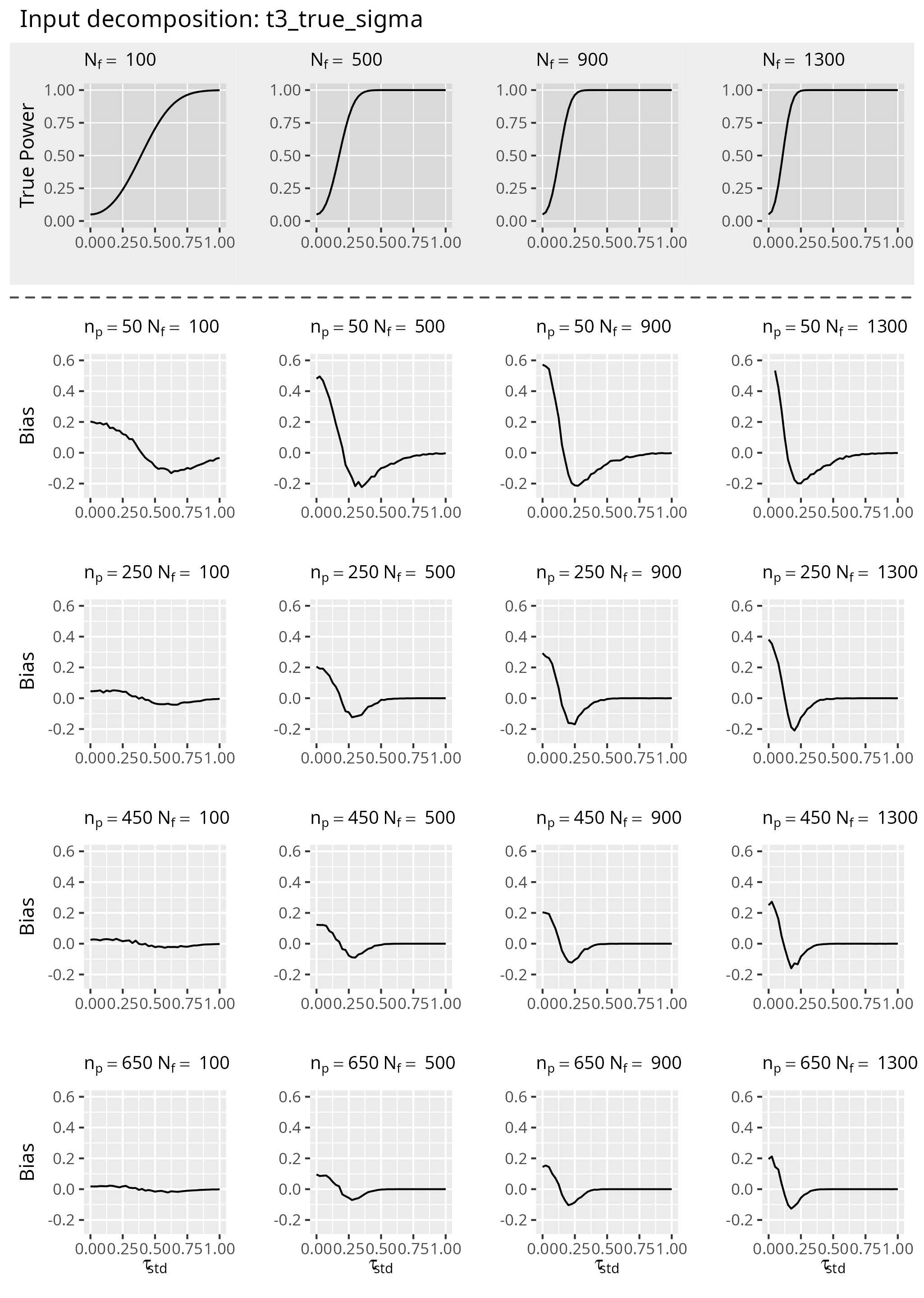}
\par\end{centering}
\caption{Simulated Bias by True Standardized Treatment Effect with Knowledge
of True $\sigma$. The top row of plots present the true power for
each full experiment sample size as a function the standardized effect
size. The remaining plots show Monte Carlo estimates of the bias of
the power estimator on the vertical axis for a given pilot sample
size (row), full experiment sample size (column) and the standardized
effect size (horizontal axis in each plot). The outcome is generated
according to a scaled student-t distribution with a degree of freedom
at 3.}
\label{fig:powerbiassim-t-true-sigma}
\end{figure}

We conduct the following Monte Carlo experiment for each combination
of the same $\taustd$, $N_{p}$ and $N_{f}$ values as in
Section \ref{sec:power}:
\begin{enumerate}
\item Randomly draw $\frac{N_{p}}{2}$ realizations of $Y$ for the treatment
group such that $Y_{1}=\mu_{1}+\epsilon_{1}$, and $\frac{N_{p}}{2}$
realizations of $Y_{0}=\mu_{c}+\epsilon_{c}$ for the control group,
where $\epsilon_{1}$ and $\epsilon_{c}$ are independently drawn
from either $\mathcal{N}(0,4^{2})$ or $\frac{4}{\sqrt{3}}t(3)$.
Such set-up indicates $S_{1}^{2}\equiv\V(Y\mid Z=1)=S_{0}^{2}\equiv\V(Y\mid Z=0)=4^{2}$,
and the true average treatment effect being $\mu_{1}-\mu_{c}$.
\item Calculate the difference-in-means estimate of the treatment effect
$\hat{\tau}$.
\item Assume that a researcher knows the true variances of $Y$ in the treatment
and control groups, $S_{1}^{2}$ and $S_{0}^{2}$, respectively. Denote
those by $\widehat{S_{1}^{2}}=\widehat{S_{0}^{2}}=4^{2}$ .
\item Estimate power using a plug-in estimator based on equation~\eqref{eq:power},
setting $\alpha=0.05$:
\[
\widehat{\psi}=1-\Phi\left(1.96-\frac{\hat{\tau}}{\sqrt{\frac{\hat{S}_{1}^{2}}{n_{f1}}+\frac{\hat{S}_{0}^{2}}{n_{f0}}}}\right)+\Phi\left(-1.96-\frac{\hat{\tau}}{\sqrt{\frac{\hat{S}_{1}^{2}}{n_{f1}}+\frac{\hat{S}_{0}^{2}}{n_{f0}}}}\right),
\]
where $n_{f0}=n_{f1}=N_{f}/2$.
\item Evaluate performance of the power estimator by repeating Steps 1 to
4 for 1,000 times and calculating Monte Carlo estimates of the bias
and the standard error.
\end{enumerate}
In Figures \ref{fig:powerbiassim-normal-true-sigma} and
\ref{fig:powerbiassim-t-true-sigma}, we use the same parameter space as Figure
\ref{fig:power-bias} for $\tau_{std}$,
$N_{p}$ and $N_{f}$, under the normal and scaled student-t DGPs,
respectively, and a different simulation procedure that assumes
the knowledge of the true $\sigma$. The simulations
look very similar to those in Figure \ref{fig:power-bias}. This
indicates, first, our observations for the bias in power estimation
is robust to a different outcome generation process (normal DGP in
Figure \ref{fig:power-bias} vs student-t DGP in Figure \ref{fig:powerbiassim-t-true-sigma}).
Second, the knowledge of the true standard deviation of the outcome
variable does not alleviate the bias in power estimation.

\paragraph*{Simulation Procedure with True $\tau$.}

\begin{figure}
\begin{centering}
\includegraphics[width=0.8\textwidth]{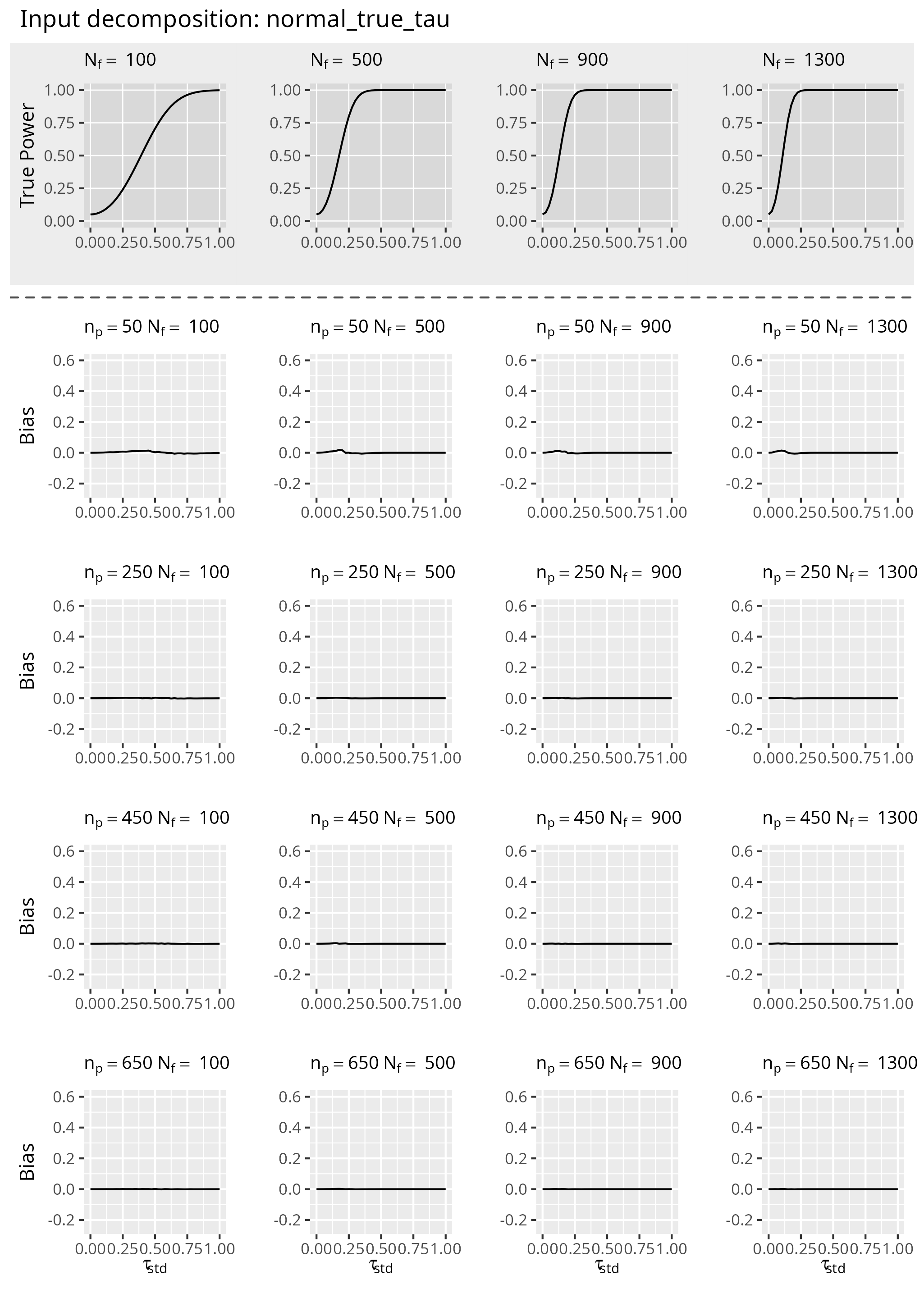}
\par\end{centering}
\caption{Simulated Bias by True Standardized Treatment Effect with Knowledge
of True $\tau$. The top row of plots present the true power for each
full experiment sample size as a function the standardized effect
size. The remaining plots show Monte Carlo estimates of the bias of
the power estimator on the vertical axis for a given pilot sample
size (row), full experiment sample size (column) and the standardized
effect size (horizontal axis in each plot). The outcome is generated
according to a normal distribution.}
\label{fig:powerbiassim-normal-true-tau}
\end{figure}

\begin{figure}
\begin{centering}
\includegraphics[width=0.8\textwidth]{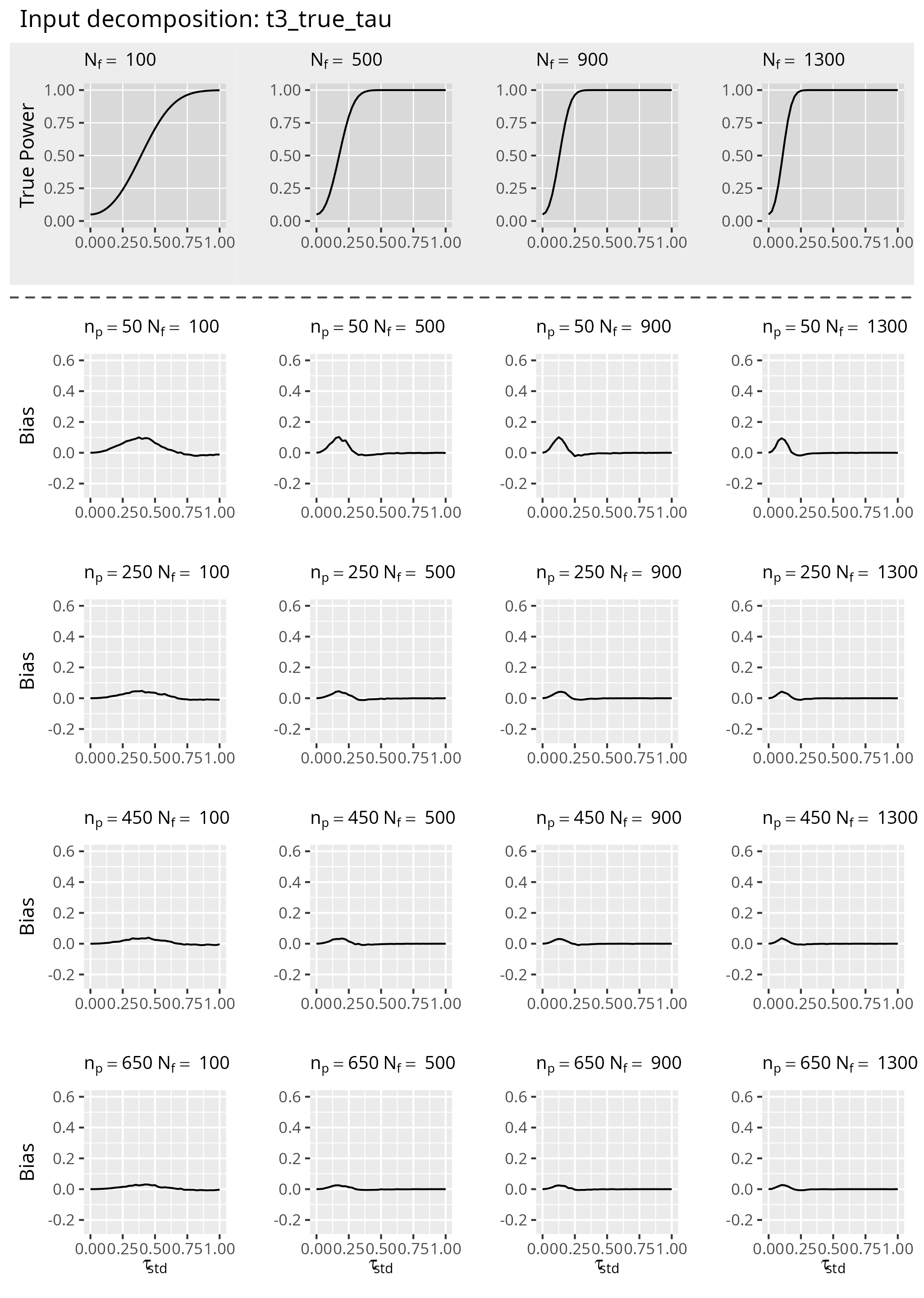}
\par\end{centering}
\caption{Simulated Bias by True Standardized Treatment Effect with Knowledge
of True $\tau$. The top row of plots present the true power for each
full experiment sample size as a function the standardized effect
size. The remaining plots show Monte Carlo estimates of the bias of
the power estimator on the vertical axis for a given pilot sample
size (row), full experiment sample size (column) and the standardized
effect size (horizontal axis in each plot). The outcome is generated
according to a scaled student-t distribution with a degree of freedom
at 3.}
\label{fig:powerbiassim-t-true-tau-1}
\end{figure}

We conduct the following Monte Carlo experiment for each combination
of the $\taustd$, $N_{p}$ and $N_{f}$ values, same as those in
Section \ref{sec:power}:
\begin{enumerate}
\item Randomly draw $\frac{N_{p}}{2}$ realizations of $Y$ for the treatment
group such that $Y_{1}=\mu_{1}+\epsilon_{1}$, and $\frac{N_{p}}{2}$
realizations of $Y_{0}=\mu_{c}+\epsilon_{c}$ for the control group,
where $\epsilon_{1}$ and $\epsilon_{c}$ are independently drawn
from either $\mathcal{N}(0,4^{2})$ or $\frac{4}{\sqrt{3}}t(3)$.
Such set-up indicates $S_{1}^{2}\equiv\V(Y\mid Z=1)=S_{0}^{2}\equiv\V(Y\mid Z=0)=4^{2}$,
and the true average treatment effect being $\mu_{1}-\mu_{c}$.
\item Assume the researcher knows the true $\mu_{1}$ and $\mu_{c}$. Let
$\hat{\tau}=\tau=\mu_{1}-\mu_{c}$.
\item Estimate $S_{1}^{2}$ and $S_{0}^{2}$ with the sample variances of
$Y$ in the treatment and control groups, respectively. Denote those
by $\widehat{S_{1}^{2}}$ and $\widehat{S_{0}^{2}}$.
\item Estimate power using a plug-in estimator based on equation~\eqref{eq:power},
setting $\alpha=0.05$:
\[
\widehat{\psi}=1-\Phi\left(1.96-\frac{\hat{\tau}}{\sqrt{\frac{\hat{S}_{1}^{2}}{n_{f1}}+\frac{\hat{S}_{0}^{2}}{n_{f0}}}}\right)+\Phi\left(-1.96-\frac{\hat{\tau}}{\sqrt{\frac{\hat{S}_{1}^{2}}{n_{f1}}+\frac{\hat{S}_{0}^{2}}{n_{f0}}}}\right),
\]
where $n_{f0}=n_{f1}=N_{f}/2$.
\item Evaluate performance of the power estimator by repeating Steps 1 to
4 for 1,000 times and calculating Monte Carlo estimates of the bias
and the standard error.
\end{enumerate}
In Figures \ref{fig:powerbiassim-normal-true-tau} and
\ref{fig:powerbiassim-t-true-tau-1}, we use the same parameter space as Figure
\ref{fig:power-bias} for $\tau_{std}$,
$N_{p}$ and $N_{f}$, under the normal and scaled student-t DGPs,
respectively, and a different simulation procedure which assumes
the knowledge of true $\tau$. The simulation
results indicate that the bias of power estimation is much smaller
compared with that in Figure \ref{fig:power-bias} and Figures
\ref{fig:powerbiassim-normal-true-sigma} and
\ref{fig:powerbiassim-t-true-sigma}.
This indicates the bias in the power estimation is mainly driven by
the imprecise estimation of $\tau$, the true treatment effect, rather
than that of $\sigma,$ the standard deviation of the outcome.

\section{Minimum Required Sample Size Results: Proofs, Remarks, and Supporting Results}
\label{app:mrss}
\label{app:mrss-divergence}

\subsection{Proof and Remarks for Proposition~\ref{prop:mrss}}
\label{app:consist-N}

\paragraph*{Technical statement of Assumption~3.}
Let $f_{\taustdhat}$ denote the density of $\taustdhat$. There exist constants
$c,\varepsilon>0$ such that either $f_{\taustdhat}(x)\geq c$ for every
$0<x<\varepsilon$ or $f_{\taustdhat}(x)\geq c$ for every
$-\varepsilon<x<0$. Thus, the density is bounded away from zero in at least
one one-sided neighborhood of zero.

Let $I_\varepsilon$ denote the corresponding one-sided interval and let
$C=4[z_{1-\alpha/2}-z_{1-\psi}]^2$. The continuous plug-in MRSS then obeys
\begin{align}
\E\!\left[\frac{C}{\taustdhat^2}\right]
&=C\int_{-\infty}^{\infty}\frac{f_{\taustdhat}(x)}{x^2}\,dx \nonumber\\
&\geq Cc\int_{I_\varepsilon}\frac{1}{x^2}\,dx
=\infty.
\label{app:eq:mrss-divergence}
\end{align}
Because the rounded MRSS is at least as large as the unrounded MRSS,
it also has an infinite mean. This proves Proposition~2. The same argument applies to the full two-sided MRSS in Equation~\eqref{app:eq:mrss-full}, which replaces $C$ with the positive constant $4d_{\alpha,\psi}^2$. Thus Proposition~\ref{prop:mrss} holds for both calculations. The condition does
not require $f(0)$ to be defined or infinite, nor does it require support on
both sides of zero.

Although not necessary, this condition is satisfied by many standard continuous sampling distributions, including normal distributions with positive variance. It therefore provides a simple sufficient condition for divergence in familiar settings. To see why it is not necessary, consider a density that approaches zero slowly enough for the mean MRSS to remain infinite. For example, suppose $\taustdhat$ has density $f(x)=2x$ for $0<x<1$, and zero elsewhere. This density approaches zero as $x\to0$, so Assumption~\ref{as:f-tau-bound} does not hold, yet
\[
\E\!\left[\frac{C}{\taustdhat^2}\right]
=2C\int_0^1\frac{1}{x}\,dx
=\infty.
\]

\paragraph*{Consistency of $\widehat{MRSS}$.} The absence of a finite mean also does not contradict consistency. If
$\taustdhat\stackrel{p}{\longrightarrow}\taustd$ and $\taustd\neq0$, then
$h(x)=C/x^2$ is continuous at $\taustd$, so the continuous mapping theorem gives
\begin{equation}
\frac{C}{\taustdhat^2}
\stackrel{p}{\longrightarrow}
\frac{C}{\taustd^2}.
\label{app:eq:mrss-consistency}
\end{equation}
Consistency is a statement about concentration as the input sample grows.
Equation~\eqref{app:eq:mrss-divergence} is a tail statement for any finite
input sample satisfying its condition. Together, the continuous-mapping result
and Proposition~2 show that convergence in probability can coexist with an
infinite MRSS mean at every finite pilot size.

\subsection{Simulations}
\label{subsec:mrss_sim}

Since MRSS has no defined expectation or variance, standard performance measures, such as bias or root mean squared errors, do not apply. We instead investigate its small-sample performance via simulations of 1,000 MRSS realizations per DGP to examine how the empirical distribution changes with different pilot sizes $N_p$ and $\taustd$. Parameters are set to match political science applications: $\taustd\in\{0.125, 0.25, 0.5, 1\}$, $N_p\in\{10,20,\ldots,5000\}$.

\paragraph*{Simulation Procedure.}
For each $\taustd$, $N_p$ combination, we run this Monte Carlo experiment:

\begin{enumerate}
\item Simulate the pilot: Draw $\frac{N_{p}}{2}$ treatment-group $Y$ values from $\mathcal{N}(\tau,4^{2})$, and $\frac{N_{p}}{2}$ control-group values from $\mathcal{N}(0,4^{2})$, where $\taustd=\tau/4$.
\item Compute the difference-in-means treatment effect estimator $\hat{\tau}$.
\item Calculate MRSS via a plug-in estimator based on equation~\eqref{eq:mrss_est}, $\alpha=0.05$, $\psi=0.8$:
\[
\widehat{MRSS}\ =\ \Bigg\lceil\frac{4\left[\Phi^{-1}\left(0.975\right)-\Phi^{-1}\left(0.2\right)\right]^{2}}{\taustdhat^{2}}\Bigg\rceil.
\]
\item Repeat Steps 1 to 3 for 1,000 times to obtain a simulated sampling distribution of $\widehat{MRSS}$.
\end{enumerate}

\begin{figure}
\centering
\includegraphics[width=0.75\textwidth]{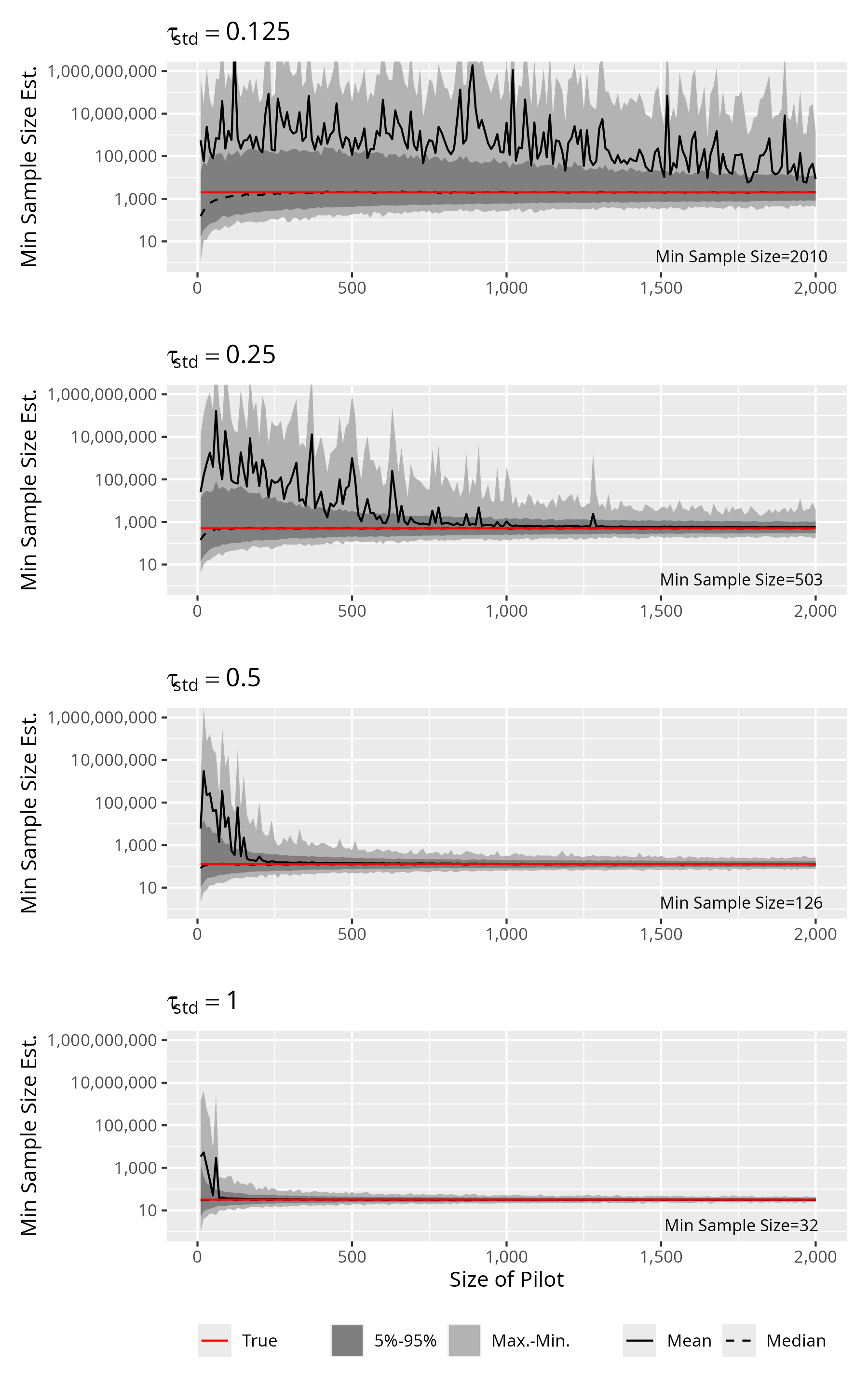}
\caption{Simulated sampling distributions of plug-in MRSS when the outcome variance is estimated. Each pilot supplies both the difference in means and the pooled within-arm variance. The panels show four true standardized effects; the shaded bands show the simulated range and central 90\% interval, and the lines show the sample mean, median, and MRSS at the true input. The vertical axis is logarithmic and displayed up to $10^9$; larger simulated values are clipped.}
\label{fig:mrss-estimated-sd}
\end{figure}

The main-text simulation standardizes $\hat{\tau}$ by the true outcome standard deviation $\sigma=4$. To examine the additional uncertainty from estimating the outcome variance, we use the same pilot samples and instead standardize $\hat{\tau}$ by the pooled within-arm standard deviation,
\[
\hat{\sigma}_{\mathrm{pooled}}=\sqrt{\frac{(n_{p1}-1)s_1^2+(n_{p0}-1)s_0^2}{N_p-2}},
\]
where $s_1^2$ and $s_0^2$ are the sample outcome variances in the treatment and control groups. We then calculate MRSS using the same formula and design parameters as above. Figure~\ref{fig:mrss-estimated-sd} presents the resulting distribution; Figure~\ref{fig:mrss-grid} in the main text presents the corresponding known-standard-deviation results.

\section{Power and MRSS with absolute pilot effect estimates}
\label{app:absolute-pilot-effect}

We show that the formal results in Section~\ref{sec:framework} hold when researchers use the magnitude of the estimated standardized effect, $A=|\taustdhat|$, as the input to a power or MRSS calculation.

\subsection{Power}
We begin with the two-sided power function in Equation~\eqref{eq:power}:
\[
g(\taustd;N_f,\alpha)
=1-\Phi\left(\Phi^{-1}\left(1-\frac{\alpha}{2}\right)-\frac{\taustd\sqrt{N_f}}{2}\right)
+\Phi\left(-\Phi^{-1}\left(1-\frac{\alpha}{2}\right)-\frac{\taustd\sqrt{N_f}}{2}\right).
\]
Let $z=\Phi^{-1}\left(1-\frac{\alpha}{2}\right)$, $c=\sqrt{N_f}/2$, and $t$ denote a standardized effect input. Using $1-\Phi(x)=\Phi(-x)$, we can write this function as
\[
g(t;N_f,\alpha)=\Phi(ct-z)+\Phi(-ct-z)=g(-t;N_f,\alpha).
\]
Consequently, for every pilot estimate,
\[
g(|\taustdhat|;N_f,\alpha)=g(\taustdhat;N_f,\alpha).
\]
Thus, $\E[g(|\taustdhat|;N_f,\alpha)]=\E[g(\taustdhat;N_f,\alpha)]$. In Section~\ref{sec:framework}, we study how $g(\taustdhat;N_f,\alpha)$ deviates from the true power $g(\taustd;N_f,\alpha)$. Those results therefore extend directly to researchers who use the absolute value of a negative pilot estimate: the average deviation from true power, or bias, and the variance of their calculated power remain the same.

\subsection{Minimum required sample size}
The approximate MRSS in Equation~\eqref{eq:mrss_est} depends on the squared pilot estimate. Therefore, using $A=|\taustdhat|$ gives the same result as using $\taustdhat$. The same is true for the full two-sided MRSS in Equation~\eqref{app:eq:mrss-full}, because $A^2=\taustdhat^2$. Thus, the distribution of calculated MRSS and Proposition~\ref{prop:mrss} remain unchanged when researchers use the absolute pilot estimate.

\section{Alternative Views on Power Analysis}
\label{app:bayes-sensitivity}

In a textbook exposition of power analysis, power calculation is typically described as a {\it conditional} exercise: researchers choose an effect size as the input and calculate the probability that their planned study would reject the null if that effect were true. Then, they may repeat the calculation for several plausible effect size inputs and report the results separately. Our approach deviates from this perspective by considering uncertainty about the input values: researchers may start with those same plausible effect sizes, but they assign probabilities to them and use those probabilities to obtain a distribution of power values or its average.

In this appendix, we provide two alternative views on how one might conceptualize this uncertainty. First, from a Bayesian perspective, our proposed approach can be thought of as a form of sensitivity analysis. The textbook procedure of varying plausible effect sizes to see how power changes is akin to sensitivity analysis \citep{rosenbaum2002}. Assigning prior probabilities to those effects adds a Bayesian perspective \citep{GelCar2014,LiuYamamoto2026}: power values associated with more plausible effects receive greater weight. If we specify this prior distribution to be the sampling distribution of the pilot estimate at a fixed true effect, it produces the same distribution of plug-in power values that we analyze. Even when these distributions differ, our findings show why uncertainty over plausible effects matters: power calculated at their average can differ from average power, and mean MRSS may be infinite.

Second, from a frequentist perspective, our analysis can be thought of as capturing the power values reported across a research community when each researcher plugs in a point estimate from a separate pilot, holding the true effect and planned design fixed. For example, with a true standardized effect of \(\taustd=0.25\), \(N_p=50\), and \(N_f=900\), the mean reported plug-in power across 1,000 simulated pilots is 0.763, compared with the true power of 0.963, which produces a difference of \(-0.201\). The reported values also vary substantially across pilots, with a standard deviation of 0.339.

Below, we provide a more detailed discussion of each of these perspectives.

\subsection{Bayesian Perspective of Scenario-Based Power Analysis}

Our main analysis motivates $\taustdhat$ as an unbiased pilot or
previous-study estimate of $\taustd$. An alternative perspective arises
when researchers assign probabilities to several plausible treatment effects
and plug them into the power function (Equation~\eqref{eq:power}).
The assigned probabilities express beliefs about the effects' plausibility,
and applying \(g(\cdot)\) to this distribution produces a distribution of power values.

Our main analysis also applies \(g(\cdot)\) to a distribution of effect-size inputs :
we study the distribution of \(\widehat\psi=g(\taustdhat;N_f,\alpha)\) induced by
\(\taustdhat\)'s sampling distribution at a fixed true effect. The two exercises differ in
where the distribution over the plugged-in value comes from -- a pilot's
sampling variability in one case, an elicited belief in the other -- but in
both cases use a distribution of effect-size inputs in the same nonlinear function. If an elicited belief about \(\taustd\) happens
to match \(\taustdhat\)'s sampling distribution at the fixed true effect, our
distribution of \(\widehat\psi\) can equivalently be read as the distribution
induced by plugging draws from that belief into \(g(\cdot)\) : the logic of
Bayesian sensitivity analysis, applied here to a different design parameter
than in its most recent use by \citet{LiuYamamoto2026}.

More broadly, the nonlinearity underlying Proposition~\ref{prop:power}'s
bias argument and Proposition~\ref{prop:mrss}'s divergence condition
(Appendix~\ref{app:mrss-divergence}) have implications for elicited beliefs
even when their distributions differ from the pilot sampling distribution.
Average power over an elicited distribution can differ from power evaluated
at its mean, and mean MRSS diverges if that distribution satisfies the near-zero
condition. Our approach complements the assessment of power across a range of hypothesized effects, as encouraged by simulation-based design tools such as DeclareDesign \citep{DeclareDesign2019}, by specifying probabilities for those effects to assess average power and MRSS.

\subsection{Repeated Sampling of Researchers}

Unbiasedness of $\hat\tau$ (Equation~\eqref{eq:std_sampling}) has a
population interpretation. If many researchers each drew an independent
pilot from the same population, their estimates of $\tau$ would average out
to the truth, even though any single pilot draw over- or under-estimates
it.

The same thought experiment applies to $\widehat\psi$. Imagine a
population of researchers who all study the same true effect $\taustd$ and
plan the same full-experiment design, but who each draw their own
independent pilot and report $\widehat\psi=g(\taustdhat;N_f,\alpha)$ based
on it. $\E[\widehat\psi]$ is the average power this population of
researchers would report, whereas $g(\taustd;N_f,\alpha)$ is the power
actually attained by their shared design at the true, common effect.
Proposition~\ref{prop:power} shows these generally differ. Even though
every researcher applies the standard procedure correctly, and even though
$\hat\tau$ itself is unbiased, the population's average reported power is
systematically miscalibrated relative to what their design actually
delivers.

The spread of $\widehat\psi$ across this population (illustrated by
simulation in Appendix~\ref{app:power-simulation}) is informative in its
own right. It describes how much two researchers studying the identical
true effect and design, but drawing different pilots, would disagree in
their reported power, purely from pilot sampling variability.

Further, this matters
beyond a single study. Funding agencies routinely use researcher-reported
power calculations to evaluate proposals and allocate resources across a
portfolio of studies. Our results imply that these self-reported values
are, as a population, both systematically offset from the power the
funded designs will actually achieve and highly variable across otherwise
comparable proposals. This complicates using any single reported number
at face value to compare studies or to gauge how well-powered a funded
research portfolio really is.

\section{MRSS selection after a ``promising'' pilot}
\label{app:selection}
\label{subsec:rmss_practice}

The simulations in the Research Note calculate MRSS for every pilot draw. A
researcher might instead calculate or report MRSS only when a pilot estimate
looks promising. Such selection excludes many estimates near zero, which
generate the largest MRSS values, and can therefore make the observed
distribution appear less variable.

Under equal allocation, the pilot two-sample $t$-statistic against the zero-effect null is $\frac{\taustdhat}{2}\sqrt{N_p}$. Suppose the researcher proceeds only if this statistic is between 1 and 2. Then $\taustdhat$ must fall between $2/\sqrt{N_p}$ and $4/\sqrt{N_p}$. Plugging this interval into
Equation~\eqref{eq:mrss_est} gives
\begin{equation}
\frac{\left[\Phi^{-1}\left(1-\frac{\alpha}{2}\right)
-\Phi^{-1}\left(1-\psi\right)\right]^2N_p}{4}
\leq \widehat{MRSS}\leq
\left[\Phi^{-1}\left(1-\frac{\alpha}{2}\right)
-\Phi^{-1}\left(1-\psi\right)\right]^2N_p.
\label{app:eq:selected-mrss-range}
\end{equation}
With $N_p=100$, $\alpha=0.05$, and target power $\psi=0.80$, integer rounding
gives an admissible MRSS range of 197 to 785. For example, a pilot
$t$-statistic of 1.5 gives $\taustdhat=0.3$ and $\widehat{MRSS}=349$.
All parameters determining this range, $\alpha$, $\psi$, and $N_p$, are known
before the pilot. Thus, the pilot provides no additional information about the
admissible minimum required sample size range.

More fundamentally, there is a one-to-one mapping between the absolute pilot
$t$-statistic, $\left|\frac{\taustdhat}{2}\sqrt{N_p}\right|$, and
$\widehat{MRSS}$. Once the decision rule has used the pilot $t$-statistic to
determine whether to proceed, the MRSS calculation merely re-expresses the
same statistic and supplies no independent information for that decision.

Selection can also discard a study with a substantively meaningful true effect
when a noisy estimate falls below the chosen threshold
\citep[see also][]{KraMinNodTin2006}. Consider $\taustd=0.25$ and $N_p=100$, with normally distributed potential outcomes within each arm. The pilot $t$-statistic then follows a noncentral $t$ distribution with 98 degrees of freedom and noncentrality parameter 1.25. Under an
illustrative rule that abandons the study when the $t$-statistic is below 1,
proceeds to the full study when it is between 1 and 2, and treats a value above
2 as already conclusive, these events have probabilities 40.1\%, 36.9\%, and 23.0\%, respectively\footnote{The probabilities are calculated in R using \texttt{p1 <- pt(1, df = 98, ncp = 1.25); p2 <- pt(2, df = 98, ncp = 1.25); 100 * c(p1, p2 - p1, 1 - p2)}.}. Thus, about two in five pilots lead the
researcher to abandon a study even though its true standardized effect is
positive and close to the median reported in the Research Note's
political-science calibration. The example is specific to this decision rule,
but it illustrates why conditioning on a promising pilot is a separate
selection problem rather than a solution to plug-in MRSS instability.

\section{Details on Data Collected from Journals}
\label{app:literature}

\label{app:litreview} We collected all publications that involve
the reporting of at least a result on an experiment on American Journal
of Political Science, American Political Science Review, Journal of
Politics and Political Analysis between 2015 and 2024. The challenge
was that it was generally not conventional for most researchers to
report standardized treatment effects. Instead, researchers almost
always reported either a t-statistic or a standard error for their
treatment effects. In addition, researchers reported the sample size
of their experiments. Hence, we recovered the estimated standardized
treatment effect with the following formula. With equal sample size
for the treated group and the control group, remembering $\hat{\tau}\stackrel{\mathrm{approx.}}{\sim}\mathcal{N}\left(\tau,\frac{4\sigma^{2}}{N_f}\right)$
and thus $\widehat{\mathbb{V}\left(\hat{\tau}\right)}$ as a consistent
estimator for $\frac{4\sigma^{2}}{N_f}$, we can recover $\taustdhat$
by
\[
\taustdhat=\frac{2\hat{\tau}}{\sqrt{\widehat{\mathbb{V}\left(\hat{\tau}\right)}\times N_{f}}}
\]
with the definition of a t-statistic $t_{\hat{\tau}}=\frac{\hat{\tau}}{\sqrt{\widehat{\mathbb{V}\left(\hat{\tau}\right)}}}$
, $\taustdhat$ can also be recovered by
\[
\taustdhat=\frac{2t_{\hat{\tau}}}{\sqrt{N_{f}}}
\]

We identified 305 publications across these four journals that involved
at least one experiment. For each experiment, we identified its main
causal quantity via the following procedure:
\begin{enumerate}
\item If the experiment reports a causal quantity in the main text, we consider
this causal quantity as its main causal quantity for the experiment.
\item If the experiment does not report a causal quantity in the main text,
but report a causal quantity in tables or figures, we consider this
causal quantity as its main causal quantity for the experiment.
\item If the experiment reports a causal quantity neither in the main text
nor in a table or figure, but report a causal quantity in the appendix,
we consider this causal quantity as its main causal quantity for the
experiment.
\end{enumerate}
Each experiment could contain multiple ``main'' causal quantities
according to the criteria above. To reduce duplicates, we used the
following rules to select one causal quantity into our collection,
and discard the others:
\begin{enumerate}
\item If there is only one causal quantity tied to the substantive research
hypothesis, we select this causal quantity into our collection.
\item If there are multiple causal quantities tied to the substantive research
hypothesis, we select the causal quantity estimated with the simplest
model.
\item If there are multiple causal quantities estimated via equivalently
simple modes, from a conservative perspective, we select the causal
quantity with the largest (standardized) size.
\item We exclude the quantity (and the publication) if the main text and
the appendix of the paper does not report at least a conventional
numeric standard error or a t-statistic (e.g. when the author adopts
permutation tests, or have just reported the results in a figure but
not numbers in the appendix) -- this means we cannot infer the standardized
treatment effects without looking into replication files.
\end{enumerate}
Our resulting dataset contain 410 effect size observations that are
either average treatment effects (ATE), or similar causal quantities
that can be estimated via difference in means. This number is larger
than the number of publications identified because some publications
contain multiple studies (experiments).

\section{Discrete outcomes and alternative reference calculations}
\label{app:alternative-tests}

\subsection{Covariate adjustment through residualization}
\label{app:covariate-adjustment}

Let $X$ denote a set of prespecified covariates and $M_X$ the corresponding
residual-maker matrix. Define the residualized outcome
$\widetilde{Y}=M_XY$ and residualized treatment $\widetilde{Z}=M_XZ$. By the
Frisch--Waugh--Lovell theorem, regressing $\widetilde{Y}$ on
$\widetilde{Z}$ produces the same treatment-effect point estimate as
regressing $Y$ on $Z$ and $X$. The two regressions also give the same conventional OLS standard error for the treatment coefficient if the residualized regression calculates its residual variance using the full model's residual degrees of freedom .

Accordingly, our results extend to a prespecified covariate-adjusted analysis
by treating $\widetilde{Y}$ as the outcome and using its residual variance in
the power calculation, provided the baseline assumptions apply to the
residualized quantities. Residualizing only $Y$ and regressing it on the
unresidualized treatment $Z$ is exactly equivalent only when $Z$ is orthogonal
to $X$.

\subsection{Other alternative calculations}
\label{app:alternative-simulations}

This subsection simulates three departures from the main text's baseline simluation of a two-sided test for normal outcomes. We conduct three different data-generation process for the outcome:
(a) the normal outcome with a one-sided test, (b) the normal outcome with a covariate-adjusted estimator and a two-sided test, and (c) the discrete outcome with a two-sided test.

Similar to Appendix~\ref{app:power-simulation}, we specify
($N_p\in\{50,250,450,650\}$, $N_f\in\{100,500,900,1300\}$, $N.MC=1{,}000$
independent pilots per cell).

\paragraph*{Normal Outcome with a One-Sided Test.}
For each $\taustd$, $N_p$, $N_f$ combination, we run this Monte Carlo
experiment:
\begin{enumerate}
\item Simulate the pilot: draw $N_p/2$ treatment-arm outcomes from
$\mathcal{N}(\tau,\sigma^2)$ and $N_p/2$ control-arm outcomes from
$\mathcal{N}(0,\sigma^2)$, with $\sigma=4$ and $\taustd=\tau/\sigma$.
\item Compute the pilot's difference-in-means estimate $\hat\tau$ and each
arm's pilot sample variance.
\item Plug $\hat\tau$ and the pilot variances into both the two-sided
plug-in power (Equation~\eqref{eq:power_est}, critical value
$z_{1-\alpha/2}=1.96$) and its one-sided analog,
$\widehat\psi_{1s}=1-\Phi(z_{1-\alpha}-\hat\tau/\widehat{se})$ with
$z_{1-\alpha}=1.645$ testing $H_0:\tau=0$ against $\tau>0$, both evaluated
at the planned full-experiment allocation $N_f/2$ per arm.
\item Repeat for $N.MC=1{,}000$ independent pilots at each combination.
\end{enumerate}

\begin{figure}[htbp]
\begin{centering}
\includegraphics[width=0.82\textwidth]{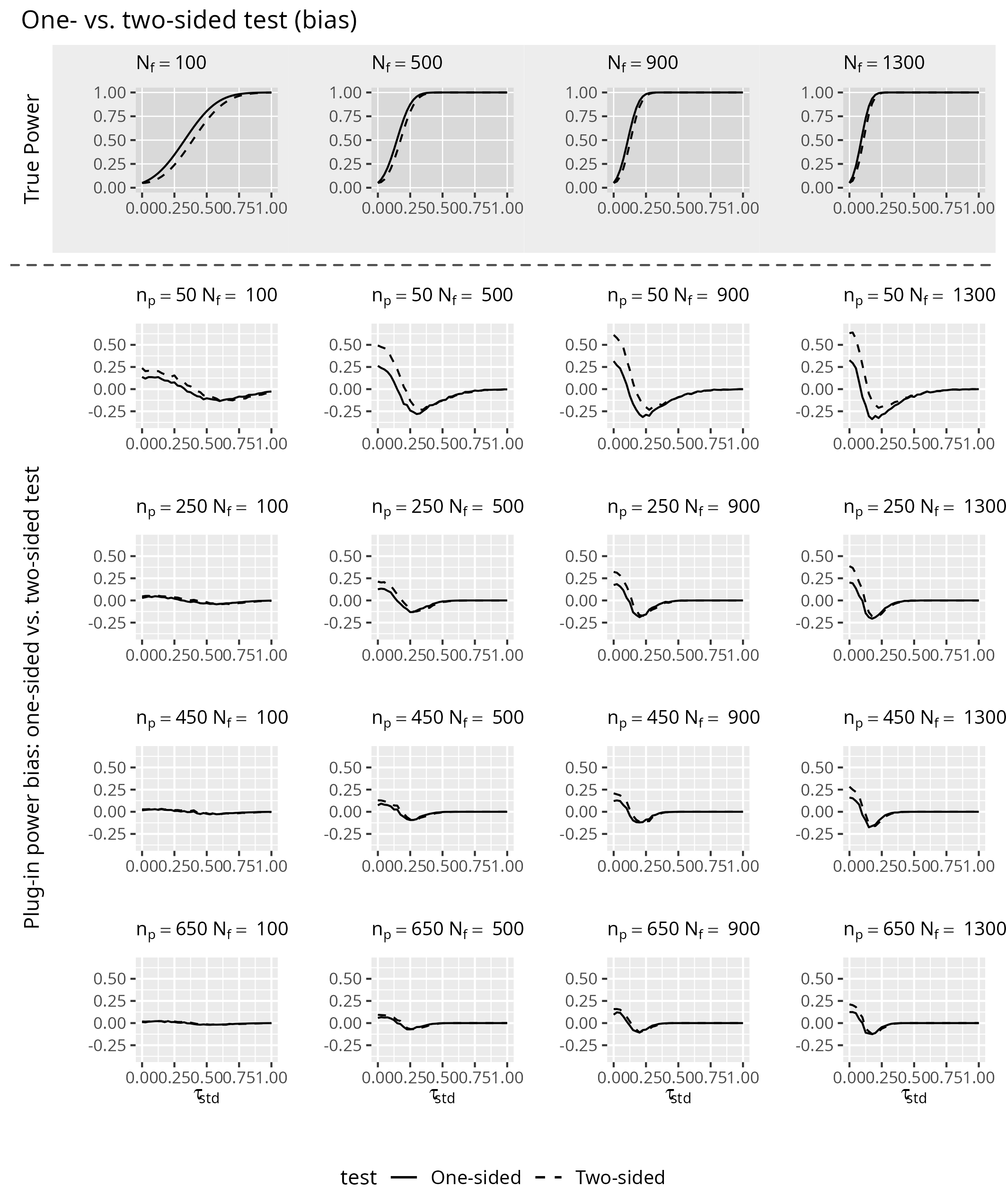}
\par\end{centering}
\caption{Plug-in power bias, one-sided versus two-sided test, by pilot size
($N_p$, rows) and planned full-experiment size ($N_f$, columns). The top
row shows true power at the shared design; solid and dashed lines
distinguish the two-sided and one-sided tests.}
\label{fig:sidedness-bias}
\end{figure}

\begin{figure}[htbp]
\begin{centering}
\includegraphics[width=0.82\textwidth]{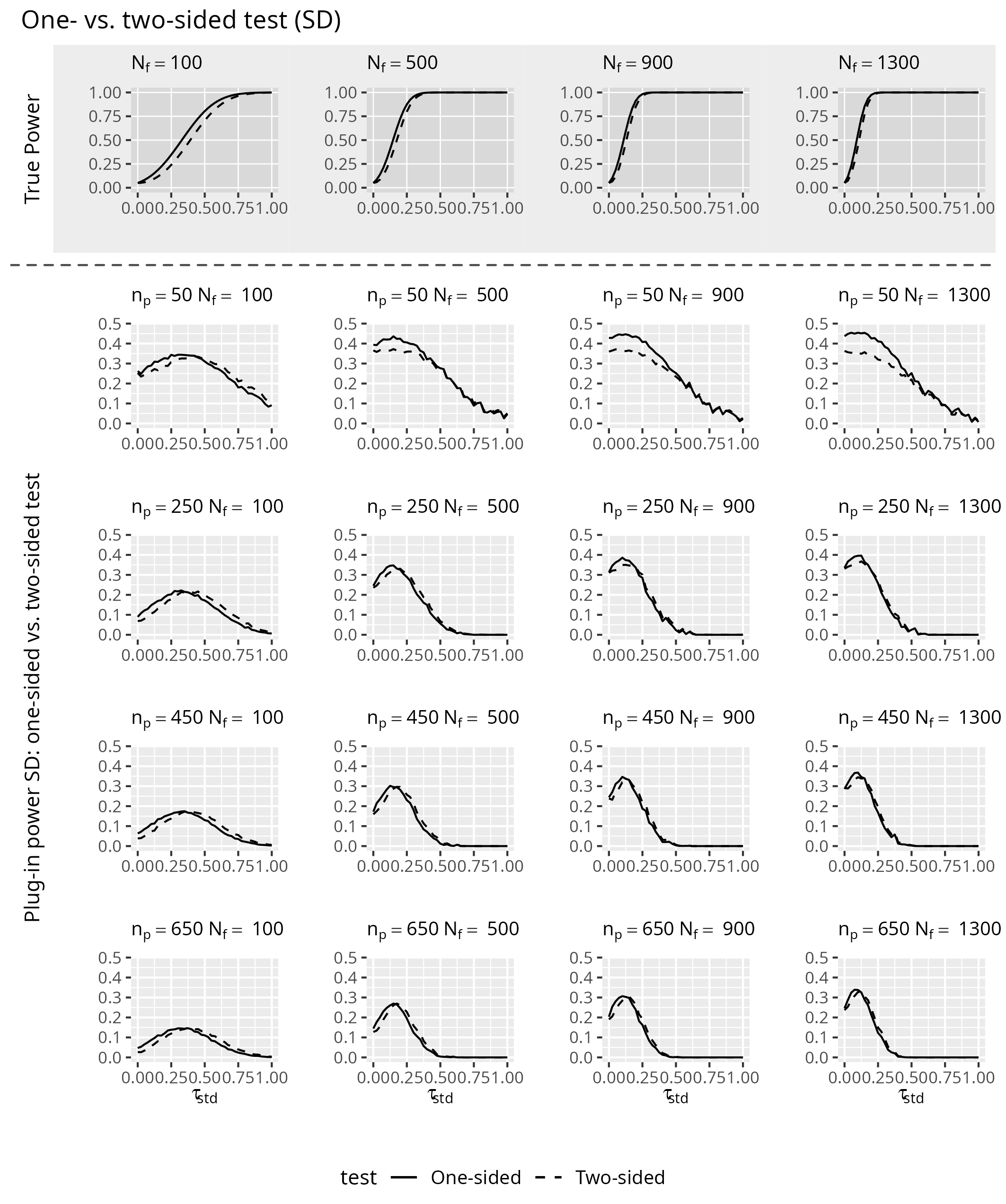}
\par\end{centering}
\caption{Standard deviation of plug-in power, one-sided versus two-sided
test, by pilot size ($N_p$, rows) and planned full-experiment size ($N_f$,
columns).}
\label{fig:sidedness-sd}
\end{figure}

 Figures~\ref{fig:sidedness-bias} and~\ref{fig:sidedness-sd} show that the one-sided calculation can also have substantial bias and sampling variation. Its curves broadly resemble those from the main simulation with a normal outcome and a two-sided test.

 \paragraph*{Normal Outcome with a Covariate-Adjusted Estimation and a Two-sided Test.}
For each $\taustd$, $N_p$, $N_f$ combination, we run this Monte Carlo
experiment:
\begin{enumerate}
\item Simulate the pilot: draw $N_p$ subjects, randomly split into
treatment ($Z=1$) and control ($Z=0$) with $N_p/2$ each. Draw a covariate
$X\sim\mathcal{N}(0,1)$ for every subject, independent of $Z$, and generate
outcomes correlated with $X$ at $\rho=\sqrt{0.75}\approx0.866$:
$Y=\tau Z+\rho\sigma X+\epsilon$,
$\epsilon\sim\mathcal{N}(0,\sigma^2(1-\rho^2))$, so the outcome's marginal
variance is $\sigma^2$ but its variance conditional on $X$ is
$\sigma^2(1-\rho^2)=0.25\sigma^2$: a covariate chosen strong enough to halve
the residual standard deviation. Thus, we should expect the curve to be visually compressed by ``half'' horizontally.
\item Compute three competing plug-in inputs from the same pilot: the
unadjusted difference-in-means $\hat\tau_{\mathrm{unadj}}$ with its pilot
arm variances; the covariate-adjusted coefficient
$\hat\tau_{\mathrm{adj}}$ from regressing $Y$ on $Z$ and $X$ jointly, with
its regression standard error rescaled from the pilot size $N_p$ to the
planned size $N_f$ by $\sqrt{N_p/N_f}$; and a residualized
estimate $\hat\tau_{\mathrm{resid}}$, obtained by regressing $Y$ on $X$
alone (not $Z$), then applying the unadjusted difference-in-means and arm
variances to the residual instead of to $Y$ itself.
\item Plug each input into the two-sided plug-in power formula
(Equation~\eqref{eq:power_est}) to obtain
$\widehat\psi_{\mathrm{unadj}}$, $\widehat\psi_{\mathrm{adj}}$, and
$\widehat\psi_{\mathrm{resid}}$.
\item Repeat for $N.MC=1{,}000$ independent pilots at each combination.
\end{enumerate}

\begin{figure}[htbp]
\begin{centering}
\includegraphics[width=0.82\textwidth]{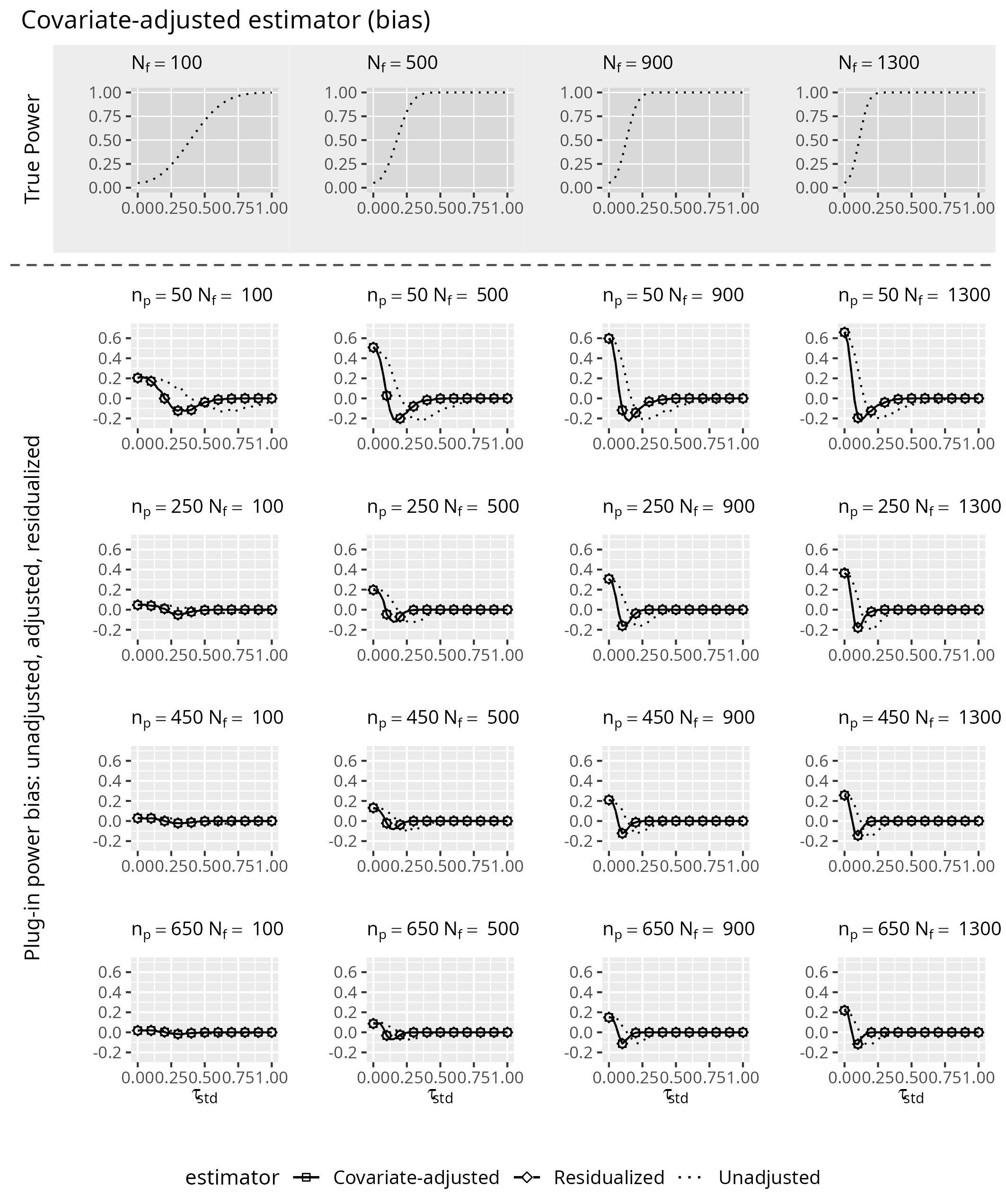}
\par\end{centering}
\caption{Plug-in power bias, unadjusted, covariate-adjusted, and
residualized estimators, by pilot size ($N_p$, rows) and planned
full-experiment size ($N_f$, columns). Square and diamond markers
distinguish the covariate-adjusted and residualized curves where they
nearly coincide.}
\label{fig:covariate-bias}
\end{figure}

\begin{figure}[htbp]
\begin{centering}
\includegraphics[width=0.82\textwidth]{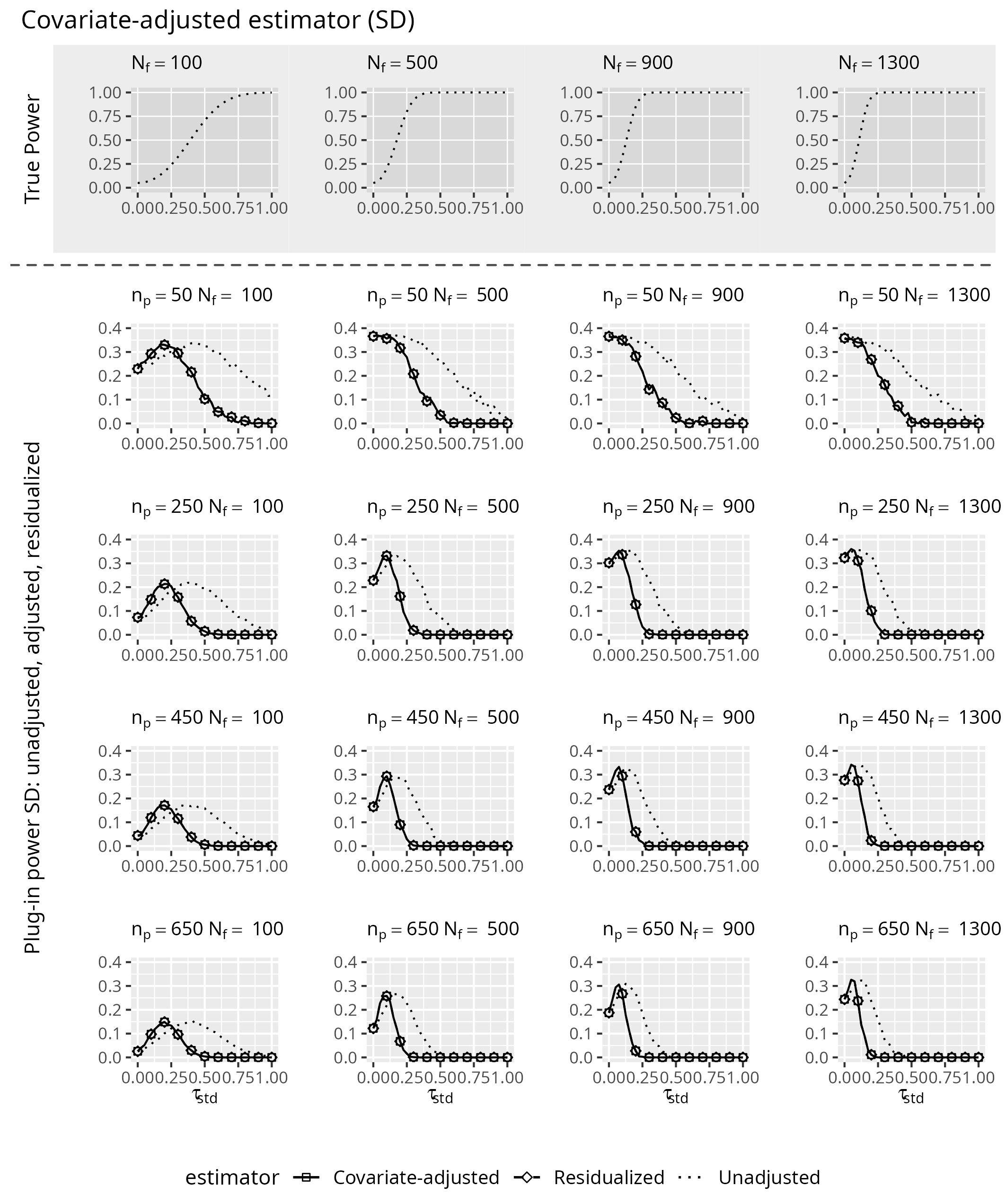}
\par\end{centering}
\caption{Standard deviation of plug-in power, unadjusted,
covariate-adjusted, and residualized estimators, by pilot
size ($N_p$, rows) and planned
full-experiment size ($N_f$, columns). Square and diamond markers
distinguish the covariate-adjusted and residualized curves where they
nearly coincide.}
\label{fig:covariate-sd}
\end{figure}

Figures~\ref{fig:covariate-bias} and~\ref{fig:covariate-sd} show plug-in power bias, measured against each calculation's own true power, and its standard deviation across pilot draws for the unadjusted, covariate-adjusted, and residualized calculations. The covariate-adjusted and residualized curves nearly coincide. Compared with the unadjusted calculation, both generally show less variation across pilots and bias curves shifted toward smaller effect sizes, although bias and variation remain.

\paragraph*{Discrete (Bernoulli) Outcomes.}
For each $\tau\in[0,0.4]$ (so $p_1=p_0+\tau$ stays within $(0,1)$ for
$p_0=0.5$), $N_p$, $N_f$ combination, we run this Monte Carlo experiment:
\begin{enumerate}
\item Simulate the pilot: draw $N_p/2$ Bernoulli$(p_1)$ outcomes in the
treatment arm and $N_p/2$ Bernoulli$(p_0)$ outcomes in the control arm,
with $p_0=0.5$.
\item Compute the pilot's sample proportions $\bar Y_1,\bar Y_0$ and sample
variances in each arm. If an arm's pilot draws are degenerate (all 0s or
all 1s, giving a sample variance of zero), a researcher could not compute a
power estimate from that pilot at all; we mark the draw inestimable and
drop it.
\item For the remaining, estimable draws, plug $\hat\tau=\bar Y_1-\bar Y_0$
and the two arm sample variances into the
two-sided plug-in power formula (Equation~\eqref{eq:power_est}) at the
planned allocation $N_f/2$ per arm.
\item Separately record whether either pilot arm was degenerate (a
``boundary hit''), to quantify how often step 2's exclusion is actually
invoked, at three smaller pilot sizes $N_p\in\{10,20,50\}$ and
$N_f\in\{100,900\}$.
\item Repeat for $N.MC=1{,}000$ independent pilots at each combination.
\end{enumerate}

\begin{figure}[htbp]
\begin{centering}
\includegraphics[width=0.82\textwidth]{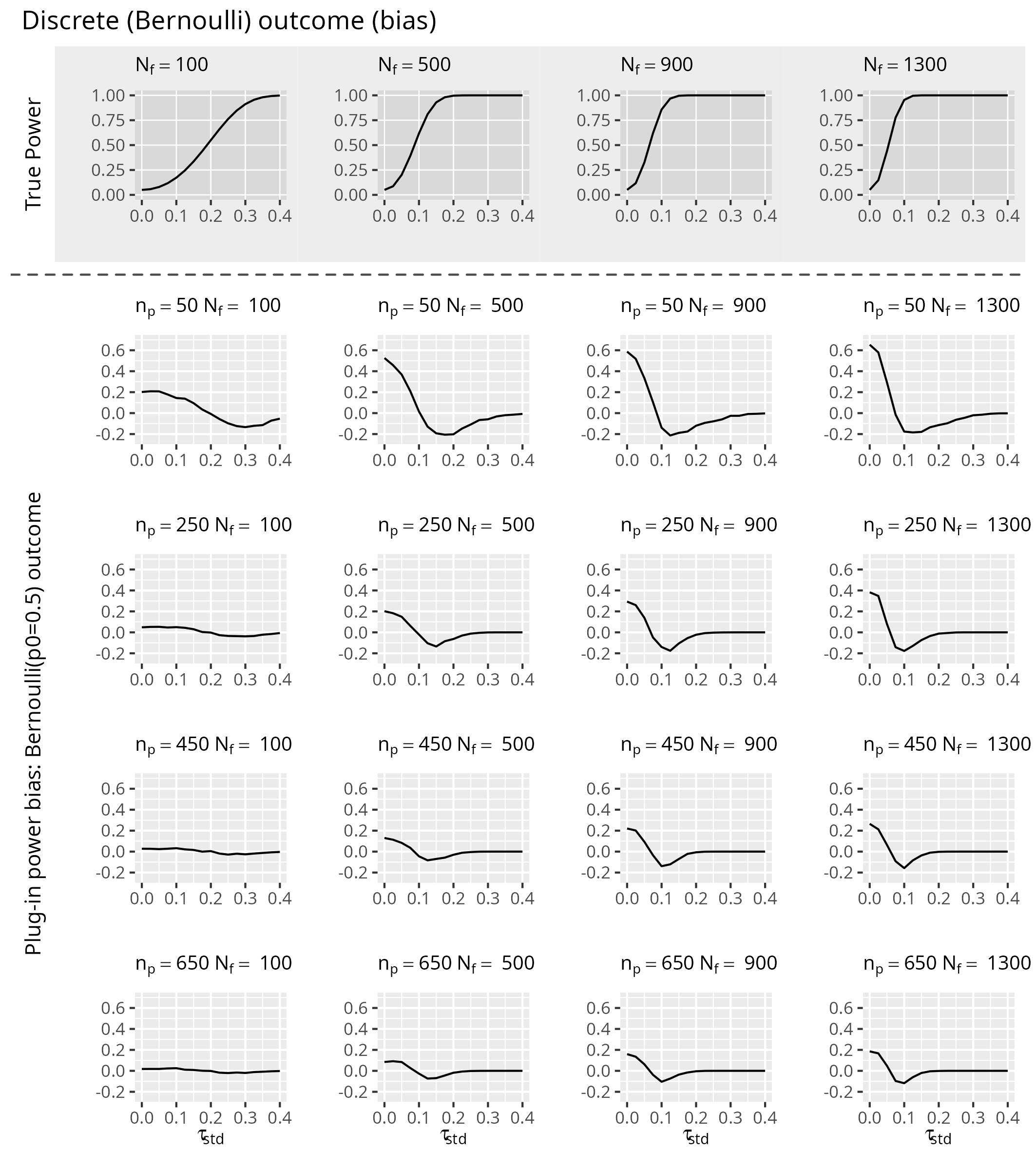}
\par\end{centering}
\caption{Plug-in power bias, Bernoulli($p_0=0.5$) outcome, by pilot size
($N_p$, rows) and planned full-experiment size ($N_f$, columns). The
horizontal axis is restricted to $\tau\in[0,0.4]$, the range simulated so
that $p_1=p_0+\tau$ remains in $(0,1)$.}
\label{fig:discrete-bias}
\end{figure}

\begin{figure}[htbp]
\begin{centering}
\includegraphics[width=0.82\textwidth]{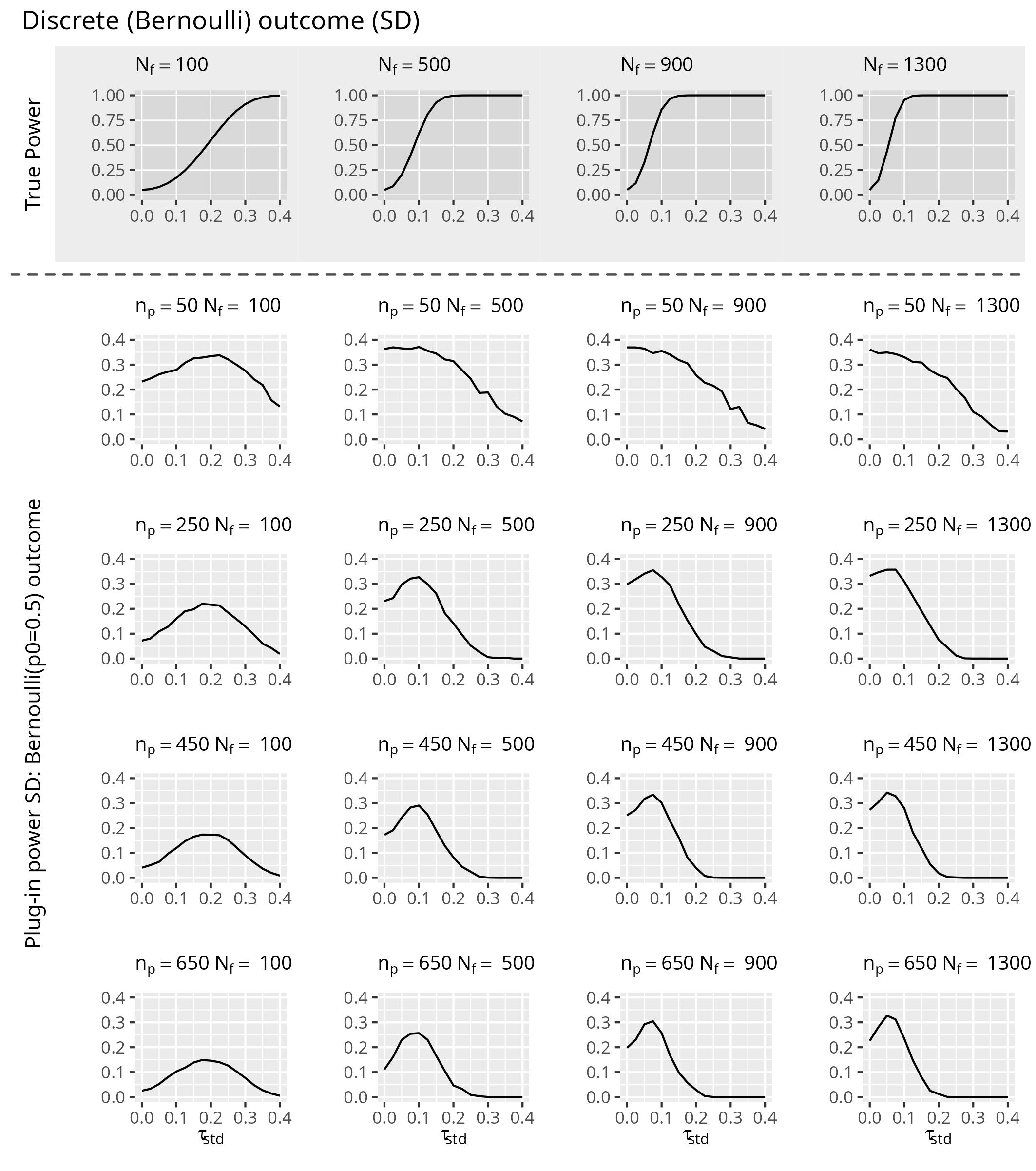}
\par\end{centering}
\caption{Standard deviation of plug-in power, Bernoulli($p_0=0.5$) outcome,
by pilot size ($N_p$, rows) and planned full-experiment size ($N_f$,
columns).}
\label{fig:discrete-sd}
\end{figure}

\begin{figure}[htbp]
\begin{centering}
\includegraphics[width=0.6\textwidth]{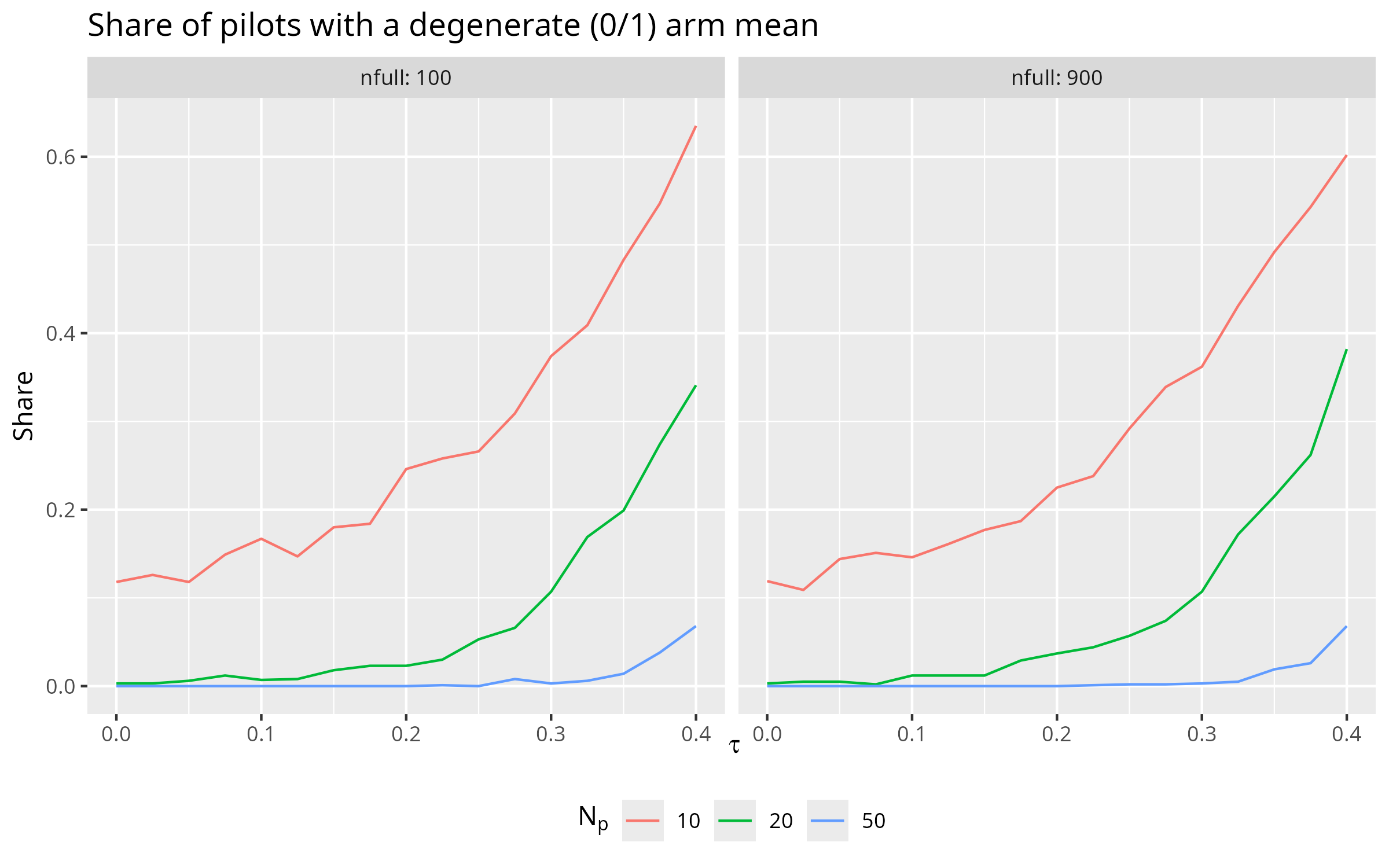}
\par\end{centering}
\caption{Share of pilots with a degenerate (all-0 or all-1) treatment or
control arm, by pilot size $N_p$ and planned full-experiment size $N_f$, at
small pilot sizes.}
\label{fig:discrete-boundary}
\end{figure}

Figures~\ref{fig:discrete-bias} and~\ref{fig:discrete-sd} show, for Bernoulli outcomes, plug-in power bias relative to true power and the standard deviation of plug-in power across nondegenerate pilot draws. We exclude draws with an all-zero or all-one arm because they yield zero sample variance even though that arm's population variance is positive. The bias and standard-deviation patterns broadly resemble those in the main simulation with a normal outcome and a two-sided test, and Figure~\ref{fig:discrete-boundary} shows how often such exclusions occur.

\clearpage
\printbibliography